\documentclass[twocolumn,aps,prl,superscriptaddress]{revtex4-2}
\usepackage{amssymb} 
\usepackage{amsmath,bm} 
\usepackage{graphicx} 
\usepackage[normalem]{ulem} 
\usepackage{multirow} 
\usepackage[colorlinks,linkcolor=blue,urlcolor=blue,citecolor=blue]{hyperref} 
\usepackage{lipsum} 
\usepackage[usenames, dvipsnames]{xcolor} 
\usepackage{tensor} 
\usepackage{isotope} 
\usepackage{amsmath} 
\usepackage{booktabs} 
\usepackage{xspace}
\usepackage{epsfig} 
\usepackage{fancyhdr}
\usepackage{pslatex}   
\usepackage{xcolor}
\usepackage{color} 

\usepackage{lineno}

\allowdisplaybreaks[4]

\begin{document}

\newcommand{\eg}{{\it e.g.}}
\newcommand{\cf}{{\it cf.}}
\newcommand{\etal}{{\it et. al.}}
\newcommand{\ie}{{\it i.e.}}
\newcommand{\be}{\begin{equation}}
\newcommand{\ee}{\end{equation}}
\newcommand{\bea}{\begin{eqnarray}}
\newcommand{\eea}{\end{eqnarray}}
\newcommand{\bef}{\begin{figure}}
\newcommand{\eef}{\end{figure}}
\newcommand{\bce}{\begin{center}}
\newcommand{\ece}{\end{center}}
\newcommand{\red}[1]{\textcolor{red}{#1}}
\newcommand{\RR}[1]{\textcolor{purple}{\bf #1}}
\newcommand{\ZT}[1]{\textcolor{blue}{#1}}
\newcommand{\redsout}{%
  \bgroup
  \markoverwith{\textcolor{red}{\rule[0.55ex]{0.3em}{0.8pt}}}%
  \ULon
}
\newcommand{\ZTdel}{%
  \leavevmode\bgroup
  \markoverwith{\textcolor{red}{\rule[0.5ex]{2pt}{1pt}}}%
  \ULon
}
\newcommand{\dd}{\text{d}}
\newcommand{\ii}{\text{i}}
\newcommand{\lsim}{\lesssim}
\newcommand{\gsim}{\gtrsim}
\newcommand{\RAA}{R_{\rm AA}}
\newcommand{\QQb}{Q\bar{Q}}
\newcommand{\bbb}{b\bar{b}}

\title{Melting of Deuteron and Antideuteron  in Hot   Hadronic Matter}

\author{Zhanduo Tang}
\email{Contact author: zdtang@fudan.edu.cn}
\affiliation{Key Laboratory of Nuclear Physics and Ion-beam Application (MOE), Institute of Modern Physics, Fudan University, Shanghai 200433, China}
\affiliation{Shanghai Research Center for Theoretical Nuclear Physics, NSFC and Fudan University, Shanghai 200438, China}
\author{Li-Yuan Zhang}
\email{Contact author: lyzhang24@m.fudan.edu.cn}
\affiliation{Key Laboratory of Nuclear Physics and Ion-beam Application (MOE), Institute of Modern Physics, Fudan University, Shanghai 200433, China}
\affiliation{Shanghai Research Center for Theoretical Nuclear Physics, NSFC and Fudan University, Shanghai 200438, China}
\author{Kai-Jia Sun}
\email{Contact author: kjsun@fudan.edu.cn}
\affiliation{Key Laboratory of Nuclear Physics and Ion-beam Application (MOE), Institute of Modern Physics, Fudan University, Shanghai 200433, China}
\affiliation{Shanghai Research Center for Theoretical Nuclear Physics, NSFC and Fudan University, Shanghai 200438, China}

\author{Nathan Holt}
\email{Contact author: nathan.holt@exchange.tamu.edu}
\affiliation{Cyclotron Institute and Department of Physics and Astronomy, Texas A\&M University, College Station, Texas 77843-3366, USA}
\author{Ralf Rapp}
\email{Contact author: rapp@comp.tamu.edu}
\affiliation{Cyclotron Institute and Department of Physics and Astronomy, Texas A\&M University, College Station, Texas 77843-3366, USA}

\author{Yu-Gang Ma}
\email{Contact author: mayugang@fudan.edu.cn}
\affiliation{Key Laboratory of Nuclear Physics and Ion-beam Application (MOE), Institute of Modern Physics, Fudan University, Shanghai 200433, China}
\affiliation{Shanghai Research Center for Theoretical Nuclear Physics, NSFC and Fudan University, Shanghai 200438, China}
\affiliation{School of Physics, East China Normal University, Shanghai 200241, China}

\date{\today}

\begin{abstract}
{
Whether deuterons and antideuterons, with a binding energy of merely $2.22\,\mathrm{MeV}$, can emerge from a hot hadronic medium with temperatures at the order of $T\sim 100~\mathrm{MeV}$, constitutes a long-standing puzzle in high-energy nuclear collisions. Here, we provide a microscopic resolution to this puzzle by investigating the in-medium properties of the deuteron with an analytical continuation of the thermodynamic nucleon-nucleon $T$-matrix into the complex energy plane. By tracking the deuteron pole in the complex energy plane, we determine the deuteron melting boundary across the plane of temperature and baryon chemical potential ($\mu_B$) and find that it is close to the chemical freeze-out line from heavy-ion collisions. At $\mu_B=0$, the (anti-)deuteron persists as a broad resonance beyond the temperature at which its binding energy vanishes and melts only at about $T=135~\mathrm{MeV}$, which is much larger than its vacuum binding energy but below the chiral crossover temperature from lattice quantum chromodynamics (LQCD). For large $\mu_B$, the deuteron dissolves more readily due to Pauli blocking. Our results provide a basis for incorporating deuteron dissolution and regeneration into dynamical descriptions of heavy-ion collisions and are particularly useful for understanding and modeling the production of light (anti-)nuclei and other more exotic states.
}
\end{abstract}


\maketitle

{\it Introduction.---}
Observations of loosely-bound light (anti-)(hyper-)nuclei  in high-energy nuclear collisions~\cite{STAR:2010gyg,STAR:2011eej,ALICE:2015rey,STAR:2023fbc,ALICE:2024djx} provide novel probes of matter--antimatter asymmetry~\cite{ALICE:2022zuz}, properties of the quark-gluon plasma~\cite{JETSCAPE:2022cob}, and indirect dark-matter searches~\cite{vonDoetinchem:2020vbj}.  
Yet deuterons and anti-deuterons, with a binding energy of only $E_b\simeq2.22~\mathrm{MeV}$~\cite{VanDerLeun:1982bhg}, are produced in strongly interacting matter with temperatures of order $100~\mathrm{MeV}$~\cite{Braun-Munzinger:2018hat}. How such weakly bound states can emerge from a medium vastly hotter than their binding energies constitutes a long-standing challenge, sometimes referred to as ``snowballs in hell'' puzzle~\cite{Donigus:2020fon,Braun-Munzinger:2018hat,Chen:2018tnh,Braaten:2024cke}.

Several theoretical approaches have addressed different aspects of this puzzle. At vanishing baryon chemical potential, statistical hadronization models reproduce the observed yields of light nuclei with a chemical freeze-out temperature of $T_{\rm ch}\simeq155$--$160~\mathrm{MeV}$~\cite{Andronic:2017pug,Braun-Munzinger:2015hba,Becattini:2012xb,STAR:2025,MaYG:2026},  although the subsequent build-up of chemical potentials may maintain their yields down to lower temperatures close to the kinetic freezeout at $T\simeq 100$\,MeV~\cite{Xu:2018jff}. In coalescence models~\cite{Scheibl:1998tk,Greco:2003xt,Fries:2008hs} light-nuclei production is calculated from nucleon phase-space distributions which are also near kinetic freeze-out. Hadronic transport approaches describe deuteron formation and breakup through pion-catalyzed reactions~\cite{Oliinychenko:2020znl,Sun:2022xjr,ALICE:2025byl,Zhang:2025tfd}, and quantum-statistical treatments account for bound and continuum nucleon correlations and their in-medium modifications~\cite{Donigus:2022haq}. More recently, the thermodynamic contact introduced in cold-atom physics has been used to determine the deuteron production rate at kinetic freeze-out~\cite{Braaten:2024cke,Wang:2026rcf}.  Although these approaches can account for the observed deuteron and antideuteron yields, they do not directly identify the thermodynamic conditions under which a deuteron remains a well-defined state in the medium.

In the present study, we determine the deuteron melting (or dissolution) boundary across the whole $T$--$\mu_B$ plane by analyzing the in-medium nucleon-nucleon ($N\text{-}N$) $T$-matrix in the complex-energy plane. At finite temperature, thermal collisions modify the deuteron masses and generate finite deuteron widths. Consequently, the deuteron peak in the spectral function can broaden and merge with the two-nucleon continuum, making it difficult to identify the deuteron as a distinct state from the spectral function at real energies.  
In the complex-energy plane, instead, the deuteron can be identified and tracked through its pole, whose disappearance (signaled by a vanishing residue) provides a microscopic melting criterion.
This pole-based approach has also been applied to other strongly interacting systems, including heavy quarkonia in the quark-gluon plasma~\cite{Tang:2025ypa} and proton-unbound nuclear systems~\cite{Lin:2025naa}. At large $\mu_B$ and low $T$, we find that deuteron dissolution is driven predominantly by the Mott effect induced by Pauli blocking~\cite{Ropke:1982ino,Ropke:1983lbc,Typel:2009sy,Hagel:2011ws}, while at small $\mu_B$ and high $T$, in contrast, the deuteron persists as a broad resonance up to $T=135\,\mathrm{MeV}$, despite its vacuum binding energy being only a few MeV.

{\it Nucleon-Nucleon $T$-matrix and Deuteron Pole at Complex Energies.--}
The thermodynamic $T$-matrix approach for $N\text{-}N$ interactions evaluated at real energies is schematically formulated as~\cite{Cabrera:2006wh,Riek:2010fk,Liu:2017qah}:
\begin{eqnarray}
T_{NN}(E,p,p') &=& V_{NN}(p,p') + \int d^3k V_{NN}(p,k) \nonumber \\
&&\times G_{NN}(E,k) T_{NN}(E,k,p') \ , \label{eq_Tm} \\
G_{NN}(E,k) &=& \int dk_0 G_{N}(E-k_0,k)G_{N}(k_0,k)\nonumber \\
&&\times [1-n_N(k_0)-n_N(E-k_0)]
\ , \label{GQQ} \\
G_{N}(k_0,k) &=& 1/[k_0-\varepsilon_{N}(k) -\Sigma_{N}(k_0,k)] \ , \label{GQ}
\end{eqnarray}
where the two-particle propagator, $G_{NN}$, is constructed from a thermal convolution of individual single-nucleon Green's functions, $G_{N}$. The Fermi-Dirac distribution function, $n_N$, in Eq.~(\ref{GQQ}) arises from a Matsubara summation, and vacuum on-shell nucleon energy is given by $\varepsilon_{N}(k)=\sqrt{M_{N}^{2}+k^{2}}$ with $M_{N}$ the vacuum nucleon mass.
 
The two essential inputs to the $T$-matrix calculation are the in-medium $N$-$N$ potential and the nucleon selfenergy, $\Sigma_N$. For the former, we adopt the potential from Ref.~\cite{Gao:1995nh}, which incorporates in-medium modifications in the vacuum Bonn potential~\cite{Machleidt:1987hj} within the one-loop quantum hadrodynamics (QHD) model. It includes $\pi$, $\sigma$, $\omega$, and $\rho$ exchanges in hot and dense nuclear matter, where the medium effects are encoded in the temperature- and density-dependent meson masses. For numerical tractability, we focus on the dominant $^3S_1$ channel and recalibrate the vacuum interaction to reproduce the experimental deuteron binding energy of $2.22\,\mathrm{MeV}$; further details are provided in the Supplemental Material. The energy- and momentum-dependent nucleon selfenergy is adopted from Ref.~\cite{vanHees:2004vt}, where it is generated from $s$-channel interactions with thermal pions through intermediate resonances ($N$, $\Delta$, $N(1440)$, $N(1535)$, $\Delta(1600)$, and $\Delta(1620)$) described by effective interaction Lagrangians. 

To assess the presence of in-medium bound states and determine their melting thresholds, analyzing spectral functions along the real-energy axis often becomes ambiguous as in-medium mass shifts and thermal broadening can cause the bound-state peak structure to merge with the two-particle continuum~\cite{Tang:2024dkz,Rothkopf:2019ipj}. We therefore extend the thermodynamic $T$-matrix formalism into the complex-energy plane using a complex-pole analysis~\cite{Tang:2025ypa}. We first compute the two-body propagator $G_{NN}$ using Eq.~\eqref{GQQ} on the real-energy axis and extract the two-body selfenergy through $\Sigma_{NN}(E,k)=E-2\varepsilon_N(k)-G_{NN}^{-1}(E,k)$~\cite{Liu:2017qah}. We then replace the real energy $E$ with a complex argument $z=E_R+iE_I$:
\begin{equation}
G_{NN}(z,k)
=
\frac{1}{z-2\varepsilon_N(k)-\Sigma_{NN}(E_R,k)} \, .
\label{Sigmabb}
\end{equation}
In operator form, the $T$-matrix is given by
\begin{equation}
T(z)
=
\frac{V}{1-G_{NN}(z)V}.
\label{Tm_complex}
\end{equation}
A bound or resonant state signals itself as a pole of $T(z)$ in the complex plane, satisfying
\begin{equation}
\det\!\left[1-G_{NN}(z_{\rm pole})V\right]=0,
\label{polecriterion}
\end{equation}
where the real and imaginary parts of the determinant vanish simultaneously. The pole position, $z_{\rm pole}=E_R^{\rm pole}+iE_I^{\rm pole}$, directly determines the in-medium  bound-state mass $M_d=E_R^{\rm pole}$ and total width $\Gamma=-2E_I^{\rm pole}$.
This definition avoids the difficulty of reliably extracting $M_d$ from the peak position in the imaginary part of the $T$-matrix, $\operatorname{Im}T$, on the real-energy axis, as the peak becomes broader with increasing deuteron width.
The pole analysis further allows us to track the in-medium evolution of the deuteron until the determinant equation no longer admits a complex-pole solution~\cite{Tang:2025ypa}.
 
We adopt pole disappearance as the deuteron melting criterion.
In the vicinity of an isolated  pole, the $T$-matrix at zero incoming and outgoing relative momenta ($p=p'=0$) can be written as
\begin{equation}
T_{NN}(z,0,0)
=\frac{\operatorname{Res}(T_{NN},z_{\rm pole})}{z-z_{\rm pole}}
+T_{NN}^{\rm ns}(z),
\label{poleexpansion}
\end{equation}
where $T_{NN}^{\rm ns}(z)$ denotes the non-singular part
of the scattering amplitude in the vicinity of the pole.
We choose zero incoming and outgoing relative momenta to display the pole structure; this choice affects the residue of the selected $T$-matrix element but not the pole position, which is fixed by Eq.~\eqref{polecriterion}.
The residue of $T_{NN}(z,0,0)$ at the deuteron pole $z_{\rm pole}$ determined from Eq.~\eqref{polecriterion} is given by
\begin{equation}
\operatorname{Res}(T_{NN},z_{\rm pole})
=\frac{1}{2\pi i}\oint_C T_{NN}(z,0,0)\,dz,
\label{residue}
\end{equation}
where $C$ is a closed contour around $z_{\rm pole}$.
While the pole position determines the deuteron mass and width, the residue measures the strength of the pole contribution to the $N\text{-}N$ scattering amplitude.
The vanishing of the residue thus signals the disappearance of
the deuteron pole contribution, motivating a melting criterion
based on the pole strength of the $T$-matrix,
\begin{equation}
\operatorname{Res}(T_{NN},z_{\rm pole})=0.
\label{meltingcriterion}
\end{equation}
For comparison, we define the in-medium deuteron binding energy using the pole mass relative to the effective two-nucleon threshold as $E_b=M_d-2M_N^{\rm eff}$, where $M_N^{\rm eff}=M_N+\operatorname{Re}\Sigma_N$.
This leads to an alternative melting criterion based on
the vanishing binding energy,
\begin{equation}
E_b=M_d-2M_N^{\rm eff}=0.
\label{zeroEbcriterion}
\end{equation}
The vanishing of the binding energy, however, need not coincide with the disappearance of the deuteron pole.
In addition to the two criteria described above, the condition $|E_b|=\Gamma$ (with $\Gamma$ denoting the deuteron width), motivated by the schematic energy uncertainty associated with a finite width, has also been used as a dissociation criterion in other studies~\cite{Kim:2018yhk,Thakur:2020ifi}.

{\it Melting of Deuteron and Antideuteron in Nuclear Matter}.--
\begin{figure}[!t]
\centering
\includegraphics[width=0.5\textwidth]{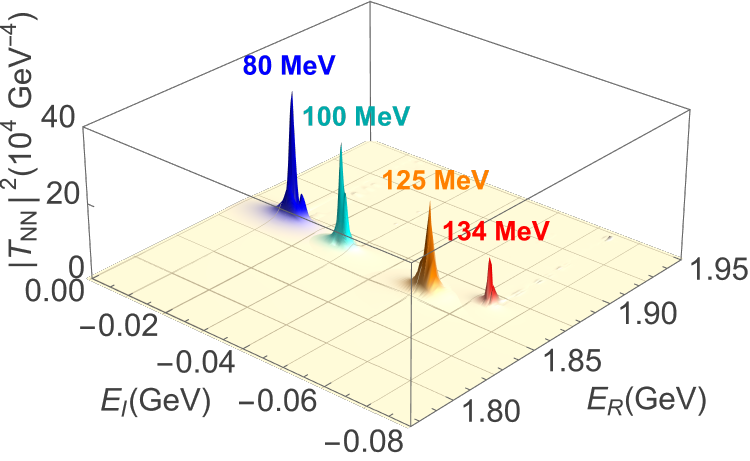}
\caption{The squared nucleon-nucleon $T$-matrix amplitude, $|T_{NN}|^2$, as a function of the real ($E_R$) and imaginary ($E_I$) parts of the energy at zero center-of-mass momentum. Results are shown for temperatures of $T = 80, 100, 125$, and $134\,\text{MeV}$. }
\label{fig_Tm_3D}
\end{figure}
We first investigate the temperature evolution of the system at zero baryon chemical potential (with pion chemical potential $\mu_\pi=0$ throughout). Figure~\ref{fig_Tm_3D} depicts the squared scattering amplitude, $|T_{NN}|^2$, in the complex energy plane at zero center-of-mass momentum for $T=80$, $100$, $125$, and $134\,\mathrm{MeV}$. The four peaks with different colors correspond to these four temperatures, respectively. As the temperature increases, the pole shifts in both $E_R$ and $E_I$, while the peak height decreases.

The distinct poles show that the deuteron remains identifiable as an in-medium state up to the melting temperature of $T=135\,\mathrm{MeV}$. As the temperature increases, the pole moves toward more negative $E_I$, corresponding to an increasing deuteron width, $\Gamma=-2E_I$. Notably, the pole remains distinct at $T=130\,\mathrm{MeV}$, where $E_b$ vanishes, showing that the loss of binding does not coincide with deuteron melting.

The left panels of Fig.~\ref{fig_Eb_Gamma_mu0} show the temperature dependence of the deuteron binding energy $E_b$ (upper panel) and width $\Gamma$ (lower panel) at $\mu_B=0$. 
As the temperature increases, $E_b$ first decreases and then increases, forming a distinct minimum near $T\simeq125\,\mathrm{MeV}$ and crossing zero at $T\simeq130\,\mathrm{MeV}$. Meanwhile, $\Gamma$ increases rapidly with temperature and becomes comparable to the medium temperature near the pole-disappearance point at $T=135\,\mathrm{MeV}$.

The non-monotonic behavior of $E_b$ directly reflects the temperature dependence of the underlying $N\text{-}N$ potential, cf.~the Supplemental Material. 
In our framework, the deuteron melting temperature is $T=135\,\mathrm{MeV}$. As shown in Fig.~\ref{Res} of the Supplemental Material, the deuteron pole residue remains sizable at $T\simeq130\,\mathrm{MeV}$ where $E_b$ vanishes, and falls to a numerically negligible value near $T=135\,\mathrm{MeV}$, where the pole disappears.
Above this temperature, the real and imaginary parts of the determinant in Eq.~\eqref{polecriterion} no longer vanish simultaneously in the complex-energy plane, which means that the $N\text{-}N$ $T$-matrix has no deuteron pole.
Although the $N\text{-}N$ potential at $T=135\,\mathrm{MeV}$ is comparable in strength to its vacuum value, $E_b$ has become positive. This behavior is primarily caused by the reduction of the effective nucleon mass, $M_N^{\rm eff}$, due to the negative real part of the nucleon selfenergy. The crossing of $E_b=0$ at $T\simeq130\,\mathrm{MeV}$ marks the transition from a bound state, for which $E_b<0$, to a resonance, for which $E_b>0$, rather than the melting of the deuteron.  The rapid increase of $|\operatorname{Im}\Sigma_N|$ with temperature produces the large deuteron width shown in the lower-left panel of Fig.~\ref{fig_Eb_Gamma_mu0}. Consequently, the deuteron survives up to $T=135\,\mathrm{MeV}$ as a well-defined but broad resonance with a width comparable to the medium temperature. At temperature above $135\,\mathrm{MeV}$, no pole solution is found because the potential is too weak to support an $N\text{-}N$ state, confirming that the deuteron has completely melted above the limiting temperature. The temperatures at which $E_b$ vanishes and the pole disappears, as well as the difference between them, are sensitive to the in-medium $N\text{-}N$ potential and will be examined below in the discussion of the deuteron melting boundaries across the $T$--$\mu_B$ phase diagram.

\begin{figure}[!t]
\centering
\includegraphics[width=0.5\textwidth]{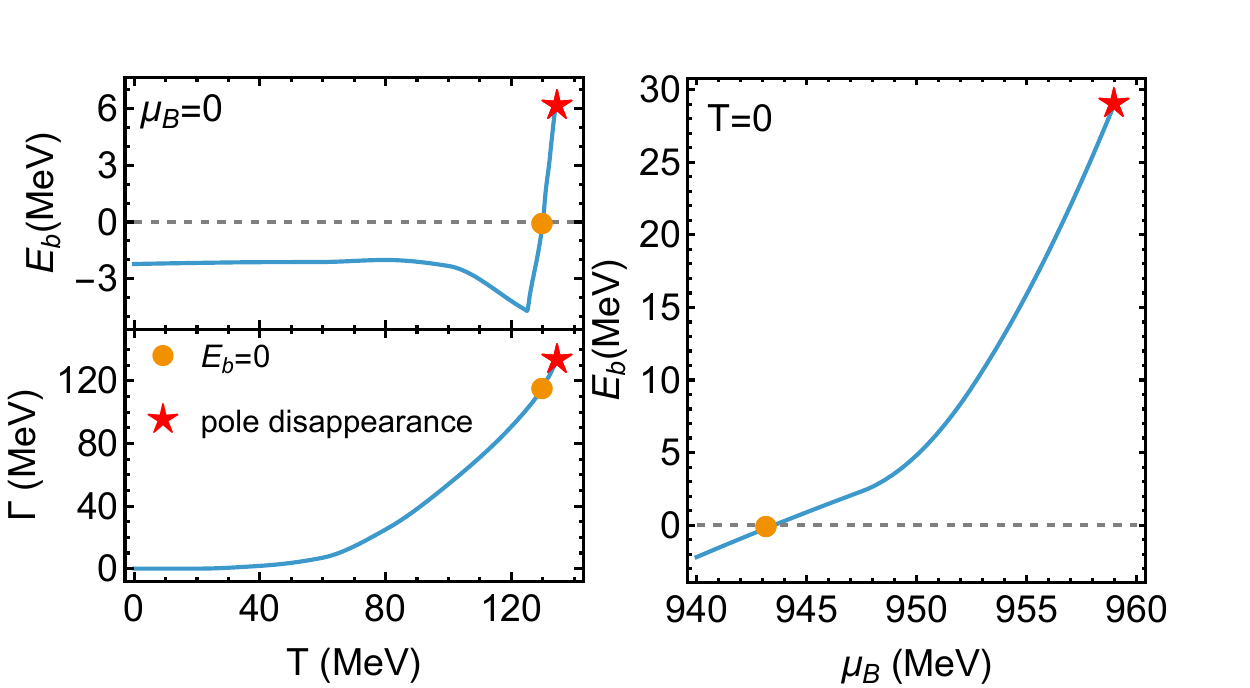}
\caption{Left panel: deuteron binding energy $E_b$ (top) and decay width $\Gamma$ (bottom) as functions of temperature ($T$) at zero baryon chemical potential ($\mu_B=0$). Right panel: $E_b$ as a function of baryon chemical potential ($\mu_B$) at zero temperature ($T=0$). The horizontal grey dashed lines indicate $E_b = 0$; the orange dots and red stars denote the temperatures/chemical potentials corresponding to $E_b=0$ and pole disappearing, respectively.}
\label{fig_Eb_Gamma_mu0}
\end{figure}

The thermal behavior at $\mu_B$=0 equally applies to antideuterons due to charge-conjugation symmetry, implying
that the corresponding $N\text{-}N$ and $\bar N\text{-}\bar N$ propagators and interaction kernels generate identical binding energies, widths, and melting temperatures.

Next, we investigate the deuteron properties as a function of baryon chemical potential at zero temperature. The right panel of Fig.~\ref{fig_Eb_Gamma_mu0} shows the $\mu_B$ dependence of the deuteron binding energy at $T=0$. 
At small $\mu_B$, the binding energy retains its vacuum value. As $\mu_B$ approaches the nucleon mass, $M_N\simeq940\,\mathrm{MeV}$, $E_b$ increases monotonically, crosses zero, and continues to increase until the pole disappears.

The behavior of deuteron dissolution results from the combined effects of the weakening of the in-medium $N\text{-}N$ potential and the stronger Pauli blocking with increasing $\mu_B$. At $T=0$, the two-body propagator in Eq.~\eqref{GQQ} contains the Pauli-blocking factor, $1-2n_N[\varepsilon_N(k)]$, which equals $1$ for unoccupied states with $\varepsilon_N(k)>\mu_B$ and $-1$ for occupied states below the Fermi surface with $\varepsilon_N(k)<\mu_B$. This factor acts as a kinematic repulsion. Together, the weakened potential and the restricted nucleon phase space reduce the attractive correlations that stabilize the deuteron. The latter effect is a manifestation of the Mott effect~\cite{MOTT:1968tyq,Ropke:1982ino,Ropke:1983lbc,Schmidt:1990oyr}. With the binding-energy convention adopted here, $E_b=0$ corresponds to the conventional Mott point, where the deuteron bound state reaches the two-nucleon threshold, although $p\text{-}n$ correlations need not vanish. Previous calculations found sizable scattering phase shifts above the Mott density, indicating the presence of correlated continuum states~\cite{Ropke:2014fia}. Such continuum correlations have also been included in calculations of the nuclear-matter equation of state or described effectively as resonances or 
quasi-deuterons~\cite{Ropke:2015tha,Typel:2020dpn,Burrello:2022tjw}. Furthermore, because thermal collisions are absent at $T=0$, the deuteron width vanishes, and the $T$-matrix pole disappears on the real axis without the substantial thermal broadening found at higher temperatures. Our framework yields a deuteron melting density of $\rho_B\simeq0.049\,\mathrm{fm}^{-3}$ based on pole disappearance, compared with $0.007\,\mathrm{fm}^{-3}$ based on the condition $E_b=0$. These values fall within the range of $0.004$--$0.1\,\mathrm{fm}^{-3}$ reported in previous theoretical studies~\cite{Typel:2009sy,Ropke:2014fia,Ropke:2015tha,Meng:2026zzm}, although most of these studies use the vanishing binding-energy condition as the conventional Mott criterion.

At positive baryon chemical potential, the deuteron and antideuteron sectors are no longer equivalent, since nucleons and antinucleons experience different medium occupation factors and selfenergies. Although both sectors should therefore be treated separately in principle, the antideuteron abundance is strongly suppressed in the baryon-rich regime considered here. In chemical equilibrium, $\mu_d=2\mu_B$ and $\mu_{\bar d}=-2\mu_B$, then the leading Boltzmann estimate gives
$\frac{n_{\bar d}}{n_d}\simeq \exp\left(-\frac{4\mu_B}{T}\right)$,
which decreases exponentially with $\mu_B/T$ and approaches zero as $T\to0$ for $\mu_B>0$. This suppression is observed in heavy-ion collisions that produce baryon-rich matter~\cite{E864:2000loc,STAR:2019sjh}. We therefore restrict our finite-$\mu_B$ analysis to deuterons.
\begin{figure}[!t]
\centering
\includegraphics[width=0.48\textwidth]{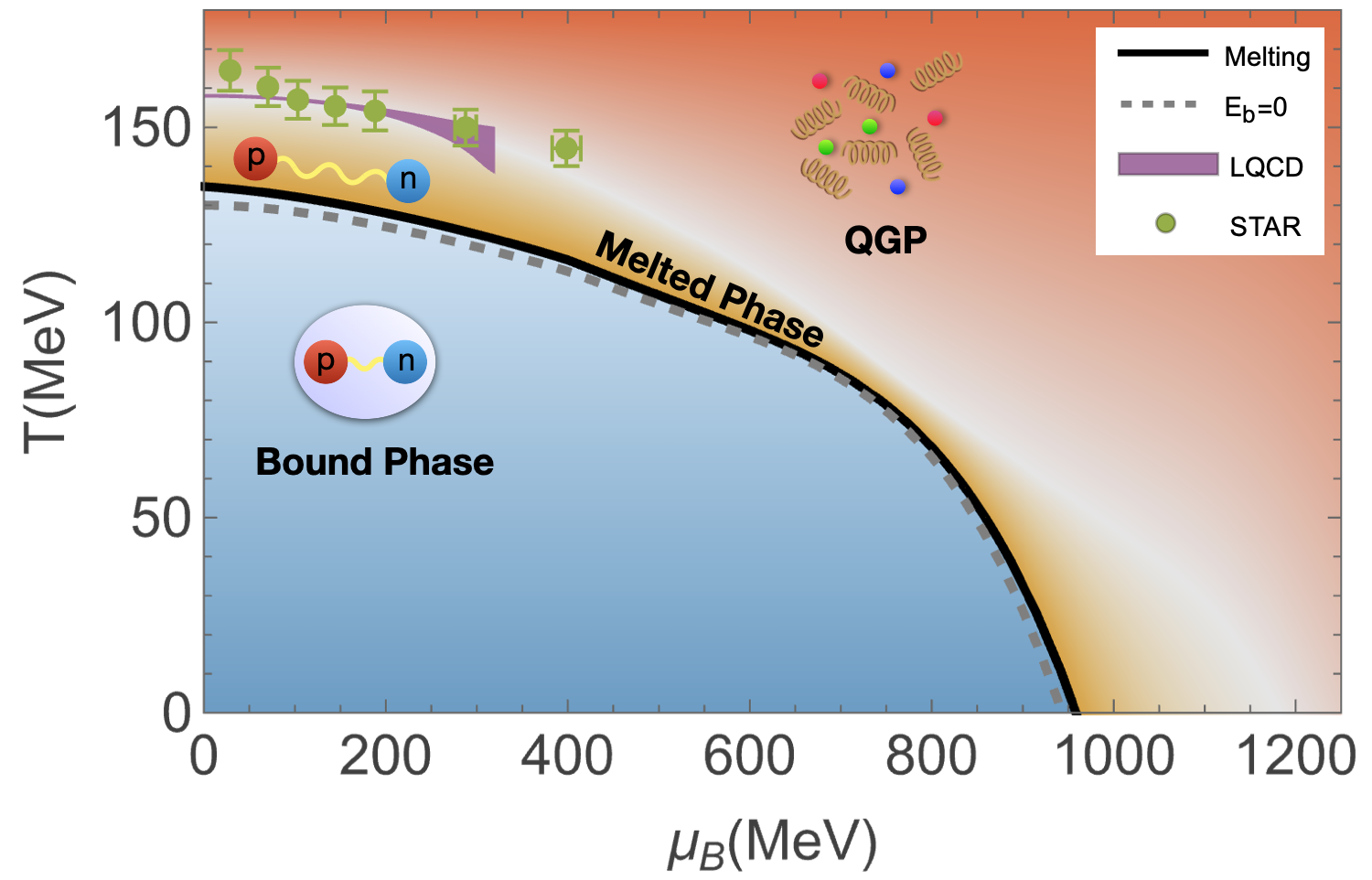}
\caption{Phase diagram in the $T\text{-}\mu_B$ plane showing the deuteron melting boundary, defined by either the pole disappearance (solid black line) or the threshold where the  binding energy vanishes ($E_b=0$, dashed grey line). These boundaries are compared with the chiral crossover from lattice QCD~\cite{Borsanyi:2024xrx,Borsanyi:2020fev}, as well as chemical freeze-out data from STAR~\cite{STAR:2017sal}. The blue-shaded region below the melting boundary indicates deuteron survival, whereas the yellow-shaded region between the melting boundary and the chiral phase transition line (diffuse white boundary from model calculation~\cite{Lu:2025pqz}) represents deuteron melting, and the red-shaded region above the chiral phase transition line indicates the QGP phase.}
\label{fig_T_mu}
\end{figure}

{\it Deuteron Melting Boundary in the Phase Diagram}.--
Using the same complex-pole analysis established at $\mu_B=0$ and $T=0$, we systematically map out the deuteron melting boundary across the full $T$--$\mu_B$ plane based on the disappearance of the $T$-matrix pole, see Fig.~\ref{fig_T_mu}. 
A prominent feature of Fig.~\ref{fig_T_mu} is that the gray-dashed $E_b=0$ line lies below the solid black pole-disappearance melting line across the entire $\mu_B$ range. Thus, the vanishing of the binding energy does not lead to immediate deuteron dissociation; instead, the deuteron persists as a well-defined resonance until the pole disappears at a higher temperature. At low $\mu_B$, the deuteron melting line lies below both the green STAR chemical freeze-out points~\cite{STAR:2017sal} and the purple lattice-QCD chiral crossover band~\cite{Borsanyi:2024xrx,Borsanyi:2020fev}. This implies that deuterons cannot survive under the conditions at chemical freeze-out or the chiral crossover and must instead be dynamically formed or regenerated during the subsequent hadronic expansion as the fireball cools below the melting boundary. The melting line therefore acts as a critical boundary for deuteron formation: above it, medium effects dissolve the coherent $N\text{-}N$ correlations, whereas below it, the cooler and more dilute medium allows the deuteron to emerge as a distinct bound state (or resonance) and with subsequent kinetics until it freeze-out. The phase diagram is thus divided into three regions: (a) a blue deuteron-survival region at low $T$ and $\mu_B$, where the deuteron exists as either a bound state or a resonance; (b) a yellow deuteron-melted region at intermediate $T$ and $\mu_B$, where nucleons can no longer form a deuteron state; and (c) the red QGP region at high $T$ and $\mu_B$ above the diffuse white chiral phase boundary~\cite{Lu:2025pqz}, where nucleons themselves (start to) lose their identity while  quarks and gluons gradually take over as the relevant degrees of freedom. 

To examine the sensitivity of deuteron dissociation to the in-medium $N\text{-}N$ potential, we compare the baseline interaction with a second potential obtained by reducing the medium-dependent contributions to the squared masses of the exchanged mesons to $30\%$ of their baseline values. At $\mu_B=0$, weaker screening leaves a stronger attraction and shifts the $E_b=0$ temperature from $130$ to $139\,\mathrm{MeV}$ and the pole-disappearance temperature from $135$ to $147\,\mathrm{MeV}$. These variations affect the quantitative location of the melting boundary and the gap between the two lines, but do not change the qualitative conclusion: with sufficient attraction, the deuteron can survive as a broad resonance at temperatures far above its vacuum binding energies, providing a plausible microscopic resolution of their puzzling production yields in heavy-ion collisions.

The above results  provide a basis for incorporating deuteron dissolution and regeneration into dynamical descriptions of heavy-ion collisions. The in-medium properties of deuteron are also relevant to nuclear astrophysics, since light clusters can occur in the warm nuclear matter encountered during core-collapse supernovae and contribute to its composition and equation of state~\cite{Typel:2009sy,Sumiyoshi:2008qv,Fischer:2020krf}. The higher density obtained from the pole-disappearance found here raises the possibility that deuteron correlations remain relevant in these systems over a wider density range than inferred from the conventional $E_b=0$ criterion. 
The interplay between the disappearance of a weakly bound state and the persistence of two-body correlations is also relevant to cold-atom physics, where short-range pair correlations are characterized by the contact~\cite{Braaten:2024cke}. A similar complex-pole analysis could be applied to weakly bound molecules in ultracold atomic gases to determine the temperature and density dependent boundary at which they no longer exist as distinct molecular excitations.

{\it Summary.---}
We have provided a microscopic resolution of the deuteron survival puzzle in hot matter by studying the corresponding in-medium proton-neutron $T$-matrix in the complex-energy plane. 
The deuteron pole directly determines its in-medium mass and width, while its disappearance, signaled by a vanishing residue, provides an unambiguous criterion for dissolution.
At $\mu_B=0$, we have estimated that the deuteron persists as a broad resonance up to temperatures of $T=135~\mathrm{MeV}$, even after its binding energy has vanished, demonstrating that the survival is not controlled by the vacuum binding-energy scale. Charge-conjugation symmetry gives the same result for the antideuteron at $\mu_B=0$. At high $\mu_B$ and low $T$, in contrast, Pauli blocking drives density-induced dissolution through the Mott effect. Extending the pole analysis across the $T$--$\mu_B$ plane reveals a pole-defined deuteron melting boundary and shows that the $E_b=0$ threshold is slightly below the melting boundary. Our results establish the thermodynamic domain in which deuterons can exist as identifiable states and provide a basis for  regeneration and dissociation reactions of light (anti-)(hyper-)nuclei into dynamical descriptions of heavy-ion collisions.

{\it Acknowledgments.--}
K. J. Sun is grateful for helpful discussions with Lie-Wen Chen, Che Ming Ko, and Rui Wang.
This work was supported in part by the National Key Research and Development Project of China under Grant No. 2024YFA1612500, the National Natural Science Foundation of China under contract Nos. 12422509, 12375121, 12688101, 12547102 and 12605213,  and by the U.S. National Science Foundation (NSF) under grant no.~PHY-2514775. The computations in this research were performed using the CFFF platform of Fudan University.


\begin{thebibliography}{61}%
\makeatletter
\providecommand \@ifxundefined [1]{%
 \@ifx{#1\undefined}
}%
\providecommand \@ifnum [1]{%
 \ifnum #1\expandafter \@firstoftwo
 \else \expandafter \@secondoftwo
 \fi
}%
\providecommand \@ifx [1]{%
 \ifx #1\expandafter \@firstoftwo
 \else \expandafter \@secondoftwo
 \fi
}%
\providecommand \natexlab [1]{#1}%
\providecommand \enquote  [1]{``#1''}%
\providecommand \bibnamefont  [1]{#1}%
\providecommand \bibfnamefont [1]{#1}%
\providecommand \citenamefont [1]{#1}%
\providecommand \href@noop [0]{\@secondoftwo}%
\providecommand \href [0]{\begingroup \@sanitize@url \@href}%
\providecommand \@href[1]{\@@startlink{#1}\@@href}%
\providecommand \@@href[1]{\endgroup#1\@@endlink}%
\providecommand \@sanitize@url [0]{\catcode `\\12\catcode `\$12\catcode
  `\&12\catcode `\#12\catcode `\^12\catcode `\_12\catcode `\%12\relax}%
\providecommand \@@startlink[1]{}%
\providecommand \@@endlink[0]{}%
\providecommand \url  [0]{\begingroup\@sanitize@url \@url }%
\providecommand \@url [1]{\endgroup\@href {#1}{\urlprefix }}%
\providecommand \urlprefix  [0]{URL }%
\providecommand \Eprint [0]{\href }%
\providecommand \doibase [0]{https://doi.org/}%
\providecommand \selectlanguage [0]{\@gobble}%
\providecommand \bibinfo  [0]{\@secondoftwo}%
\providecommand \bibfield  [0]{\@secondoftwo}%
\providecommand \translation [1]{[#1]}%
\providecommand \BibitemOpen [0]{}%
\providecommand \bibitemStop [0]{}%
\providecommand \bibitemNoStop [0]{.\EOS\space}%
\providecommand \EOS [0]{\spacefactor3000\relax}%
\providecommand \BibitemShut  [1]{\csname bibitem#1\endcsname}%
\let\auto@bib@innerbib\@empty
\bibitem [{\citenamefont {Abelev}\ \emph {et~al.}(2010)\citenamefont {Abelev}
  \emph {et~al.}}]{STAR:2010gyg}%
  \BibitemOpen
  \bibfield  {author} {\bibinfo {author} {\bibfnamefont {B.~I.}\ \bibnamefont
  {Abelev}} \emph {et~al.} (\bibinfo {collaboration} {STAR}),\ }\bibfield
  {title} {\bibinfo {title} {{Observation of an Antimatter Hypernucleus}},\
  }\href {https://doi.org/10.1126/science.1183980} {\bibfield  {journal}
  {\bibinfo  {journal} {Science}\ }\textbf {\bibinfo {volume} {328}},\ \bibinfo
  {pages} {58} (\bibinfo {year} {2010})},\ \Eprint
  {https://arxiv.org/abs/1003.2030} {arXiv:1003.2030 [nucl-ex]} \BibitemShut
  {NoStop}%
\bibitem [{\citenamefont {Agakishiev}\ \emph {et~al.}(2011)\citenamefont
  {Agakishiev} \emph {et~al.}}]{STAR:2011eej}%
  \BibitemOpen
  \bibfield  {author} {\bibinfo {author} {\bibfnamefont {H.}~\bibnamefont
  {Agakishiev}} \emph {et~al.} (\bibinfo {collaboration} {STAR}),\ }\bibfield
  {title} {\bibinfo {title} {{Observation of the antimatter helium-4
  nucleus}},\ }\href {https://doi.org/10.1038/nature10079} {\bibfield
  {journal} {\bibinfo  {journal} {Nature}\ }\textbf {\bibinfo {volume} {473}},\
  \bibinfo {pages} {353} (\bibinfo {year} {2011})},\ \bibinfo {note} {[Erratum:
  Nature 475, 412 (2011)]},\ \Eprint {https://arxiv.org/abs/1103.3312}
  {arXiv:1103.3312 [nucl-ex]} \BibitemShut {NoStop}%
\bibitem [{\citenamefont {Adam}\ \emph {et~al.}(2015)\citenamefont {Adam} \emph
  {et~al.}}]{ALICE:2015rey}%
  \BibitemOpen
  \bibfield  {author} {\bibinfo {author} {\bibfnamefont {J.}~\bibnamefont
  {Adam}} \emph {et~al.} (\bibinfo {collaboration} {ALICE}),\ }\bibfield
  {title} {\bibinfo {title} {{Precision measurement of the mass difference
  between light nuclei and anti-nuclei with the ALICE experiment at the LHC}},\
  }\href {https://doi.org/10.1038/nphys3432} {\bibfield  {journal} {\bibinfo
  {journal} {Nature Phys.}\ }\textbf {\bibinfo {volume} {11}},\ \bibinfo
  {pages} {811} (\bibinfo {year} {2015})},\ \Eprint
  {https://arxiv.org/abs/1508.03986} {arXiv:1508.03986 [nucl-ex]} \BibitemShut
  {NoStop}%
\bibitem [{\citenamefont {Abdulhamid}\ \emph {et~al.}(2024)\citenamefont
  {Abdulhamid} \emph {et~al.}}]{STAR:2023fbc}%
  \BibitemOpen
  \bibfield  {author} {\bibinfo {author} {\bibfnamefont {M.}~\bibnamefont
  {Abdulhamid}} \emph {et~al.} (\bibinfo {collaboration} {STAR}),\ }\bibfield
  {title} {\bibinfo {title} {{Observation of the antimatter hypernucleus
  ${}_{\bar{{\boldsymbol{\Lambda }}}}{}^{{\bf{4}}}\bar{{\bf{H}}}$}},\ }\href
  {https://doi.org/10.1038/s41586-024-07823-0} {\bibfield  {journal} {\bibinfo
  {journal} {Nature}\ }\textbf {\bibinfo {volume} {632}},\ \bibinfo {pages}
  {1026} (\bibinfo {year} {2024})},\ \Eprint {https://arxiv.org/abs/2310.12674}
  {arXiv:2310.12674 [nucl-ex]} \BibitemShut {NoStop}%
\bibitem [{\citenamefont {Acharya}\ \emph
  {et~al.}(2025{\natexlab{a}})\citenamefont {Acharya} \emph
  {et~al.}}]{ALICE:2024djx}%
  \BibitemOpen
  \bibfield  {author} {\bibinfo {author} {\bibfnamefont {S.}~\bibnamefont
  {Acharya}} \emph {et~al.} (\bibinfo {collaboration} {ALICE}),\ }\bibfield
  {title} {\bibinfo {title} {{First Measurement of $A$ = 4 Hypernuclei and
  Antihypernuclei at the LHC}},\ }\href
  {https://doi.org/10.1103/PhysRevLett.134.162301} {\bibfield  {journal}
  {\bibinfo  {journal} {Phys. Rev. Lett.}\ }\textbf {\bibinfo {volume} {134}},\
  \bibinfo {pages} {162301} (\bibinfo {year} {2025}{\natexlab{a}})},\ \Eprint
  {https://arxiv.org/abs/2410.17769} {arXiv:2410.17769 [nucl-ex]} \BibitemShut
  {NoStop}%
\bibitem [{\citenamefont {Acharya}\ \emph {et~al.}(2023)\citenamefont {Acharya}
  \emph {et~al.}}]{ALICE:2022zuz}%
  \BibitemOpen
  \bibfield  {author} {\bibinfo {author} {\bibfnamefont {S.}~\bibnamefont
  {Acharya}} \emph {et~al.} (\bibinfo {collaboration} {ALICE}),\ }\bibfield
  {title} {\bibinfo {title} {{Measurement of anti-$^{3}$He nuclei absorption in
  matter and impact on their propagation in the Galaxy}},\ }\href
  {https://doi.org/10.1038/s41567-022-01804-8} {\bibfield  {journal} {\bibinfo
  {journal} {Nature Phys.}\ }\textbf {\bibinfo {volume} {19}},\ \bibinfo
  {pages} {61} (\bibinfo {year} {2023})},\ \Eprint
  {https://arxiv.org/abs/2202.01549} {arXiv:2202.01549 [nucl-ex]} \BibitemShut
  {NoStop}%
\bibitem [{\citenamefont {Everett}\ \emph {et~al.}(2022)\citenamefont {Everett}
  \emph {et~al.}}]{JETSCAPE:2022cob}%
  \BibitemOpen
  \bibfield  {author} {\bibinfo {author} {\bibfnamefont {D.}~\bibnamefont
  {Everett}} \emph {et~al.} (\bibinfo {collaboration} {JETSCAPE}),\ }\bibfield
  {title} {\bibinfo {title} {{Role of bulk viscosity in deuteron production in
  ultrarelativistic nuclear collisions}},\ }\href
  {https://doi.org/10.1103/PhysRevC.106.064901} {\bibfield  {journal} {\bibinfo
   {journal} {Phys. Rev. C}\ }\textbf {\bibinfo {volume} {106}},\ \bibinfo
  {pages} {064901} (\bibinfo {year} {2022})},\ \Eprint
  {https://arxiv.org/abs/2203.08286} {arXiv:2203.08286 [hep-ph]} \BibitemShut
  {NoStop}%
\bibitem [{\citenamefont {von Doetinchem}\ \emph {et~al.}(2020)\citenamefont
  {von Doetinchem} \emph {et~al.}}]{vonDoetinchem:2020vbj}%
  \BibitemOpen
  \bibfield  {author} {\bibinfo {author} {\bibfnamefont {P.}~\bibnamefont {von
  Doetinchem}} \emph {et~al.},\ }\bibfield  {title} {\bibinfo {title}
  {{Cosmic-ray antinuclei as messengers of new physics: status and outlook for
  the new decade}},\ }\href {https://doi.org/10.1088/1475-7516/2020/08/035}
  {\bibfield  {journal} {\bibinfo  {journal} {JCAP}\ }\textbf {\bibinfo
  {volume} {08}},\ \bibinfo {pages} {035}},\ \Eprint
  {https://arxiv.org/abs/2002.04163} {arXiv:2002.04163 [astro-ph.HE]}
  \BibitemShut {NoStop}%
\bibitem [{\citenamefont {Van Der~Leun}\ and\ \citenamefont
  {Alderliesten}(1982)}]{VanDerLeun:1982bhg}%
  \BibitemOpen
  \bibfield  {author} {\bibinfo {author} {\bibfnamefont {C.}~\bibnamefont {Van
  Der~Leun}}\ and\ \bibinfo {author} {\bibfnamefont {C.}~\bibnamefont
  {Alderliesten}},\ }\bibfield  {title} {\bibinfo {title} {{The deuteron
  binding energy}},\ }\href {https://doi.org/10.1016/0375-9474(82)90105-1}
  {\bibfield  {journal} {\bibinfo  {journal} {Nucl. Phys. A}\ }\textbf
  {\bibinfo {volume} {380}},\ \bibinfo {pages} {261} (\bibinfo {year}
  {1982})}\BibitemShut {NoStop}%
\bibitem [{\citenamefont {Braun-Munzinger}\ and\ \citenamefont
  {D{\"o}nigus}(2019)}]{Braun-Munzinger:2018hat}%
  \BibitemOpen
  \bibfield  {author} {\bibinfo {author} {\bibfnamefont {P.}~\bibnamefont
  {Braun-Munzinger}}\ and\ \bibinfo {author} {\bibfnamefont {B.}~\bibnamefont
  {D{\"o}nigus}},\ }\bibfield  {title} {\bibinfo {title} {{Loosely-bound
  objects produced in nuclear collisions at the LHC}},\ }\href
  {https://doi.org/10.1016/j.nuclphysa.2019.02.006} {\bibfield  {journal}
  {\bibinfo  {journal} {Nucl. Phys. A}\ }\textbf {\bibinfo {volume} {987}},\
  \bibinfo {pages} {144} (\bibinfo {year} {2019})},\ \Eprint
  {https://arxiv.org/abs/1809.04681} {arXiv:1809.04681 [nucl-ex]} \BibitemShut
  {NoStop}%
\bibitem [{\citenamefont {D{\"o}nigus}(2020)}]{Donigus:2020fon}%
  \BibitemOpen
  \bibfield  {author} {\bibinfo {author} {\bibfnamefont {B.}~\bibnamefont
  {D{\"o}nigus}},\ }\bibfield  {title} {\bibinfo {title} {{Selected highlights
  of the production of light (anti-)(hyper-)nuclei in ultra-relativistic
  heavy-ion collisions}},\ }\href
  {https://doi.org/10.1140/epja/s10050-020-00275-w} {\bibfield  {journal}
  {\bibinfo  {journal} {Eur. Phys. J. A}\ }\textbf {\bibinfo {volume} {56}},\
  \bibinfo {pages} {280} (\bibinfo {year} {2020})}\BibitemShut {NoStop}%
\bibitem [{\citenamefont {Chen}\ \emph {et~al.}(2018)\citenamefont {Chen},
  \citenamefont {Keane}, \citenamefont {Ma}, \citenamefont {Tang},\ and\
  \citenamefont {Xu}}]{Chen:2018tnh}%
  \BibitemOpen
  \bibfield  {author} {\bibinfo {author} {\bibfnamefont {J.}~\bibnamefont
  {Chen}}, \bibinfo {author} {\bibfnamefont {D.}~\bibnamefont {Keane}},
  \bibinfo {author} {\bibfnamefont {Y.-G.}\ \bibnamefont {Ma}}, \bibinfo
  {author} {\bibfnamefont {A.}~\bibnamefont {Tang}},\ and\ \bibinfo {author}
  {\bibfnamefont {Z.}~\bibnamefont {Xu}},\ }\bibfield  {title} {\bibinfo
  {title} {{Antinuclei in Heavy-Ion Collisions}},\ }\href
  {https://doi.org/10.1016/j.physrep.2018.07.002} {\bibfield  {journal}
  {\bibinfo  {journal} {Phys. Rept.}\ }\textbf {\bibinfo {volume} {760}},\
  \bibinfo {pages} {1} (\bibinfo {year} {2018})},\ \Eprint
  {https://arxiv.org/abs/1808.09619} {arXiv:1808.09619 [nucl-ex]} \BibitemShut
  {NoStop}%
\bibitem [{\citenamefont {Braaten}\ \emph {et~al.}(2025)\citenamefont
  {Braaten}, \citenamefont {Ingles},\ and\ \citenamefont
  {Pickett}}]{Braaten:2024cke}%
  \BibitemOpen
  \bibfield  {author} {\bibinfo {author} {\bibfnamefont {E.}~\bibnamefont
  {Braaten}}, \bibinfo {author} {\bibfnamefont {K.}~\bibnamefont {Ingles}},\
  and\ \bibinfo {author} {\bibfnamefont {J.}~\bibnamefont {Pickett}},\
  }\bibfield  {title} {\bibinfo {title} {{Explaining Snowball-in-Hell Phenomena
  in Heavy-Ion Collisions Using a Novel Thermodynamic Variable}},\ }\href
  {https://doi.org/10.1103/7cjr-fgdw} {\bibfield  {journal} {\bibinfo
  {journal} {Phys. Rev. Lett.}\ }\textbf {\bibinfo {volume} {134}},\ \bibinfo
  {pages} {252301} (\bibinfo {year} {2025})},\ \Eprint
  {https://arxiv.org/abs/2408.03935} {arXiv:2408.03935 [hep-ph]} \BibitemShut
  {NoStop}%
\bibitem [{\citenamefont {Andronic}\ \emph {et~al.}(2018)\citenamefont
  {Andronic}, \citenamefont {Braun-Munzinger}, \citenamefont {Redlich},\ and\
  \citenamefont {Stachel}}]{Andronic:2017pug}%
  \BibitemOpen
  \bibfield  {author} {\bibinfo {author} {\bibfnamefont {A.}~\bibnamefont
  {Andronic}}, \bibinfo {author} {\bibfnamefont {P.}~\bibnamefont
  {Braun-Munzinger}}, \bibinfo {author} {\bibfnamefont {K.}~\bibnamefont
  {Redlich}},\ and\ \bibinfo {author} {\bibfnamefont {J.}~\bibnamefont
  {Stachel}},\ }\bibfield  {title} {\bibinfo {title} {{Decoding the phase
  structure of QCD via particle production at high energy}},\ }\href
  {https://doi.org/10.1038/s41586-018-0491-6} {\bibfield  {journal} {\bibinfo
  {journal} {Nature}\ }\textbf {\bibinfo {volume} {561}},\ \bibinfo {pages}
  {321} (\bibinfo {year} {2018})},\ \Eprint {https://arxiv.org/abs/1710.09425}
  {arXiv:1710.09425 [nucl-th]} \BibitemShut {NoStop}%
\bibitem [{\citenamefont {Braun-Munzinger}\ \emph {et~al.}(2016)\citenamefont
  {Braun-Munzinger}, \citenamefont {Koch}, \citenamefont {Sch{\"a}fer},\ and\
  \citenamefont {Stachel}}]{Braun-Munzinger:2015hba}%
  \BibitemOpen
  \bibfield  {author} {\bibinfo {author} {\bibfnamefont {P.}~\bibnamefont
  {Braun-Munzinger}}, \bibinfo {author} {\bibfnamefont {V.}~\bibnamefont
  {Koch}}, \bibinfo {author} {\bibfnamefont {T.}~\bibnamefont {Sch{\"a}fer}},\
  and\ \bibinfo {author} {\bibfnamefont {J.}~\bibnamefont {Stachel}},\
  }\bibfield  {title} {\bibinfo {title} {{Properties of hot and dense matter
  from relativistic heavy ion collisions}},\ }\href
  {https://doi.org/10.1016/j.physrep.2015.12.003} {\bibfield  {journal}
  {\bibinfo  {journal} {Phys. Rept.}\ }\textbf {\bibinfo {volume} {621}},\
  \bibinfo {pages} {76} (\bibinfo {year} {2016})},\ \Eprint
  {https://arxiv.org/abs/1510.00442} {arXiv:1510.00442 [nucl-th]} \BibitemShut
  {NoStop}%
\bibitem [{\citenamefont {Becattini}\ \emph {et~al.}(2013)\citenamefont
  {Becattini}, \citenamefont {Bleicher}, \citenamefont {Kollegger},
  \citenamefont {Schuster}, \citenamefont {Steinheimer},\ and\ \citenamefont
  {Stock}}]{Becattini:2012xb}%
  \BibitemOpen
  \bibfield  {author} {\bibinfo {author} {\bibfnamefont {F.}~\bibnamefont
  {Becattini}}, \bibinfo {author} {\bibfnamefont {M.}~\bibnamefont {Bleicher}},
  \bibinfo {author} {\bibfnamefont {T.}~\bibnamefont {Kollegger}}, \bibinfo
  {author} {\bibfnamefont {T.}~\bibnamefont {Schuster}}, \bibinfo {author}
  {\bibfnamefont {J.}~\bibnamefont {Steinheimer}},\ and\ \bibinfo {author}
  {\bibfnamefont {R.}~\bibnamefont {Stock}},\ }\bibfield  {title} {\bibinfo
  {title} {{Hadron Formation in Relativistic Nuclear Collisions and the QCD
  Phase Diagram}},\ }\href {https://doi.org/10.1103/PhysRevLett.111.082302}
  {\bibfield  {journal} {\bibinfo  {journal} {Phys. Rev. Lett.}\ }\textbf
  {\bibinfo {volume} {111}},\ \bibinfo {pages} {082302} (\bibinfo {year}
  {2013})},\ \Eprint {https://arxiv.org/abs/1212.2431} {arXiv:1212.2431
  [nucl-th]} \BibitemShut {NoStop}%
\bibitem [{\citenamefont {Aboona}\ \emph {et~al.}(2025)\citenamefont {Aboona}
  \emph {et~al.}}]{STAR:2025}%
  \BibitemOpen
  \bibfield  {author} {\bibinfo {author} {\bibfnamefont {B.~E.}\ \bibnamefont
  {Aboona}} \emph {et~al.} (\bibinfo {collaboration} {STAR}),\ }\bibfield
  {title} {\bibinfo {title} {{Temperature measurement of Quark-Gluon plasma at
  different stages}},\ }\href {https://doi.org/10.1038/s41467-025-63216-5}
  {\bibfield  {journal} {\bibinfo  {journal} {Nature Comm.}\ }\textbf {\bibinfo
  {volume} {16}},\ \bibinfo {pages} {9098} (\bibinfo {year}
  {2025})}\BibitemShut {NoStop}%
\bibitem [{\citenamefont {Ma}(2026)}]{MaYG:2026}%
  \BibitemOpen
  \bibfield  {author} {\bibinfo {author} {\bibfnamefont {Y.~G.}\ \bibnamefont
  {Ma}},\ }\bibfield  {title} {\bibinfo {title} {Probing the temperature of the
  quark soup at trillions of degrees},\ }\href
  {https://doi.org/10.1007/s41365-025-01859-1} {\bibfield  {journal} {\bibinfo
  {journal} {Nucl. Sci. Tech.}\ }\textbf {\bibinfo {volume} {37}},\ \bibinfo
  {pages} {51} (\bibinfo {year} {2026})}\BibitemShut {NoStop}%
\bibitem [{\citenamefont {Xu}\ and\ \citenamefont {Rapp}(2019)}]{Xu:2018jff}%
  \BibitemOpen
  \bibfield  {author} {\bibinfo {author} {\bibfnamefont {X.}~\bibnamefont
  {Xu}}\ and\ \bibinfo {author} {\bibfnamefont {R.}~\bibnamefont {Rapp}},\
  }\bibfield  {title} {\bibinfo {title} {{Production of light nuclei at thermal
  freezeout in ultrarelativistic heavy-ion collisions}},\ }\href
  {https://doi.org/10.1140/epja/i2019-12757-7} {\bibfield  {journal} {\bibinfo
  {journal} {Eur. Phys. J. A}\ }\textbf {\bibinfo {volume} {55}},\ \bibinfo
  {pages} {68} (\bibinfo {year} {2019})},\ \Eprint
  {https://arxiv.org/abs/1809.04024} {arXiv:1809.04024 [nucl-th]} \BibitemShut
  {NoStop}%
\bibitem [{\citenamefont {Scheibl}\ and\ \citenamefont
  {Heinz}(1999)}]{Scheibl:1998tk}%
  \BibitemOpen
  \bibfield  {author} {\bibinfo {author} {\bibfnamefont {R.}~\bibnamefont
  {Scheibl}}\ and\ \bibinfo {author} {\bibfnamefont {U.~W.}\ \bibnamefont
  {Heinz}},\ }\bibfield  {title} {\bibinfo {title} {{Coalescence and flow in
  ultrarelativistic heavy ion collisions}},\ }\href
  {https://doi.org/10.1103/PhysRevC.59.1585} {\bibfield  {journal} {\bibinfo
  {journal} {Phys. Rev. C}\ }\textbf {\bibinfo {volume} {59}},\ \bibinfo
  {pages} {1585} (\bibinfo {year} {1999})},\ \Eprint
  {https://arxiv.org/abs/nucl-th/9809092} {arXiv:nucl-th/9809092} \BibitemShut
  {NoStop}%
\bibitem [{\citenamefont {Greco}\ \emph {et~al.}(2003)\citenamefont {Greco},
  \citenamefont {Ko},\ and\ \citenamefont {Levai}}]{Greco:2003xt}%
  \BibitemOpen
  \bibfield  {author} {\bibinfo {author} {\bibfnamefont {V.}~\bibnamefont
  {Greco}}, \bibinfo {author} {\bibfnamefont {C.~M.}\ \bibnamefont {Ko}},\ and\
  \bibinfo {author} {\bibfnamefont {P.}~\bibnamefont {Levai}},\ }\bibfield
  {title} {\bibinfo {title} {{Parton coalescence and anti-proton / pion anomaly
  at RHIC}},\ }\href {https://doi.org/10.1103/PhysRevLett.90.202302} {\bibfield
   {journal} {\bibinfo  {journal} {Phys. Rev. Lett.}\ }\textbf {\bibinfo
  {volume} {90}},\ \bibinfo {pages} {202302} (\bibinfo {year} {2003})},\
  \Eprint {https://arxiv.org/abs/nucl-th/0301093} {arXiv:nucl-th/0301093}
  \BibitemShut {NoStop}%
\bibitem [{\citenamefont {Fries}\ \emph {et~al.}(2008)\citenamefont {Fries},
  \citenamefont {Greco},\ and\ \citenamefont {Sorensen}}]{Fries:2008hs}%
  \BibitemOpen
  \bibfield  {author} {\bibinfo {author} {\bibfnamefont {R.~J.}\ \bibnamefont
  {Fries}}, \bibinfo {author} {\bibfnamefont {V.}~\bibnamefont {Greco}},\ and\
  \bibinfo {author} {\bibfnamefont {P.}~\bibnamefont {Sorensen}},\ }\bibfield
  {title} {\bibinfo {title} {{Coalescence Models For Hadron Formation From
  Quark Gluon Plasma}},\ }\href
  {https://doi.org/10.1146/annurev.nucl.58.110707.171134} {\bibfield  {journal}
  {\bibinfo  {journal} {Ann. Rev. Nucl. Part. Sci.}\ }\textbf {\bibinfo
  {volume} {58}},\ \bibinfo {pages} {177} (\bibinfo {year} {2008})},\ \Eprint
  {https://arxiv.org/abs/0807.4939} {arXiv:0807.4939 [nucl-th]} \BibitemShut
  {NoStop}%
\bibitem [{\citenamefont {Oliinychenko}\ \emph {et~al.}(2021)\citenamefont
  {Oliinychenko}, \citenamefont {Shen},\ and\ \citenamefont
  {Koch}}]{Oliinychenko:2020znl}%
  \BibitemOpen
  \bibfield  {author} {\bibinfo {author} {\bibfnamefont {D.}~\bibnamefont
  {Oliinychenko}}, \bibinfo {author} {\bibfnamefont {C.}~\bibnamefont {Shen}},\
  and\ \bibinfo {author} {\bibfnamefont {V.}~\bibnamefont {Koch}} (\bibinfo
  {collaboration} {SMASH}),\ }\bibfield  {title} {\bibinfo {title} {{Deuteron
  production in AuAu collisions at $\sqrt{s_{NN}}=$7{\textendash}200 GeV via
  pion catalysis}},\ }\href {https://doi.org/10.1103/PhysRevC.103.034913}
  {\bibfield  {journal} {\bibinfo  {journal} {Phys. Rev. C}\ }\textbf {\bibinfo
  {volume} {103}},\ \bibinfo {pages} {034913} (\bibinfo {year} {2021})},\
  \Eprint {https://arxiv.org/abs/2009.01915} {arXiv:2009.01915 [hep-ph]}
  \BibitemShut {NoStop}%
\bibitem [{\citenamefont {Sun}\ \emph {et~al.}(2024)\citenamefont {Sun},
  \citenamefont {Wang}, \citenamefont {Ko}, \citenamefont {Ma},\ and\
  \citenamefont {Shen}}]{Sun:2022xjr}%
  \BibitemOpen
  \bibfield  {author} {\bibinfo {author} {\bibfnamefont {K.-J.}\ \bibnamefont
  {Sun}}, \bibinfo {author} {\bibfnamefont {R.}~\bibnamefont {Wang}}, \bibinfo
  {author} {\bibfnamefont {C.~M.}\ \bibnamefont {Ko}}, \bibinfo {author}
  {\bibfnamefont {Y.-G.}\ \bibnamefont {Ma}},\ and\ \bibinfo {author}
  {\bibfnamefont {C.}~\bibnamefont {Shen}},\ }\bibfield  {title} {\bibinfo
  {title} {{Unveiling the dynamics of little-bang nucleosynthesis}},\ }\href
  {https://doi.org/10.1038/s41467-024-45474-x} {\bibfield  {journal} {\bibinfo
  {journal} {Nature Commun.}\ }\textbf {\bibinfo {volume} {15}},\ \bibinfo
  {pages} {1074} (\bibinfo {year} {2024})},\ \Eprint
  {https://arxiv.org/abs/2207.12532} {arXiv:2207.12532 [nucl-th]} \BibitemShut
  {NoStop}%
\bibitem [{\citenamefont {Acharya}\ \emph
  {et~al.}(2025{\natexlab{b}})\citenamefont {Acharya} \emph
  {et~al.}}]{ALICE:2025byl}%
  \BibitemOpen
  \bibfield  {author} {\bibinfo {author} {\bibfnamefont {S.}~\bibnamefont
  {Acharya}} \emph {et~al.} (\bibinfo {collaboration} {ALICE}),\ }\bibfield
  {title} {\bibinfo {title} {{Observation of deuteron and antideuteron
  formation from resonance-decay nucleons}},\ }\href
  {https://doi.org/10.1038/s41586-025-09775-5} {\bibfield  {journal} {\bibinfo
  {journal} {Nature}\ }\textbf {\bibinfo {volume} {648}},\ \bibinfo {pages}
  {306} (\bibinfo {year} {2025}{\natexlab{b}})},\ \Eprint
  {https://arxiv.org/abs/2504.02393} {arXiv:2504.02393 [nucl-ex]} \BibitemShut
  {NoStop}%
\bibitem [{\citenamefont {Zhang}\ \emph {et~al.}(2025)\citenamefont {Zhang},
  \citenamefont {Zhang}, \citenamefont {Ko}, \citenamefont {Ma}, \citenamefont
  {Shou}, \citenamefont {Sun}, \citenamefont {Tang}, \citenamefont {Wang},\
  and\ \citenamefont {Zhang}}]{Zhang:2025tfd}%
  \BibitemOpen
  \bibfield  {author} {\bibinfo {author} {\bibfnamefont {L.-Y.}\ \bibnamefont
  {Zhang}}, \bibinfo {author} {\bibfnamefont {Z.-H.}\ \bibnamefont {Zhang}},
  \bibinfo {author} {\bibfnamefont {C.~M.}\ \bibnamefont {Ko}}, \bibinfo
  {author} {\bibfnamefont {Y.-G.}\ \bibnamefont {Ma}}, \bibinfo {author}
  {\bibfnamefont {Q.-Y.}\ \bibnamefont {Shou}}, \bibinfo {author}
  {\bibfnamefont {K.-J.}\ \bibnamefont {Sun}}, \bibinfo {author} {\bibfnamefont
  {Z.-D.}\ \bibnamefont {Tang}}, \bibinfo {author} {\bibfnamefont
  {R.}~\bibnamefont {Wang}},\ and\ \bibinfo {author} {\bibfnamefont
  {S.}~\bibnamefont {Zhang}},\ }\bibfield  {title} {\bibinfo {title} {{Shedding
  Light on (Anti-)nuclei Production with Pion-Nucleus Femtoscopy}},\
  }\href@noop {} {\  (\bibinfo {year} {2025})},\ \Eprint
  {https://arxiv.org/abs/2511.10298} {arXiv:2511.10298 [nucl-th]} \BibitemShut
  {NoStop}%
\bibitem [{\citenamefont {D{\"o}nigus}\ \emph {et~al.}(2022)\citenamefont
  {D{\"o}nigus}, \citenamefont {R{\"o}pke},\ and\ \citenamefont
  {Blaschke}}]{Donigus:2022haq}%
  \BibitemOpen
  \bibfield  {author} {\bibinfo {author} {\bibfnamefont {B.}~\bibnamefont
  {D{\"o}nigus}}, \bibinfo {author} {\bibfnamefont {G.}~\bibnamefont
  {R{\"o}pke}},\ and\ \bibinfo {author} {\bibfnamefont {D.}~\bibnamefont
  {Blaschke}},\ }\bibfield  {title} {\bibinfo {title} {{Deuteron yields from
  heavy-ion collisions at energies available at the CERN Large Hadron Collider:
  Continuum correlations and in-medium effects}},\ }\href
  {https://doi.org/10.1103/PhysRevC.106.044908} {\bibfield  {journal} {\bibinfo
   {journal} {Phys. Rev. C}\ }\textbf {\bibinfo {volume} {106}},\ \bibinfo
  {pages} {044908} (\bibinfo {year} {2022})},\ \Eprint
  {https://arxiv.org/abs/2206.10376} {arXiv:2206.10376 [nucl-th]} \BibitemShut
  {NoStop}%
\bibitem [{\citenamefont {Wang}\ \emph {et~al.}(2026)\citenamefont {Wang},
  \citenamefont {Tang}, \citenamefont {Xu}, \citenamefont {Yang},\ and\
  \citenamefont {Zha}}]{Wang:2026rcf}%
  \BibitemOpen
  \bibfield  {author} {\bibinfo {author} {\bibfnamefont {X.}~\bibnamefont
  {Wang}}, \bibinfo {author} {\bibfnamefont {Z.}~\bibnamefont {Tang}}, \bibinfo
  {author} {\bibfnamefont {Z.}~\bibnamefont {Xu}}, \bibinfo {author}
  {\bibfnamefont {C.}~\bibnamefont {Yang}},\ and\ \bibinfo {author}
  {\bibfnamefont {W.}~\bibnamefont {Zha}},\ }\bibfield  {title} {\bibinfo
  {title} {{Effective Contact Theory for Exotic Loosely Bound States in
  Strongly Interacting Expanding Matter}},\ }\href@noop {} {\  (\bibinfo {year}
  {2026})},\ \Eprint {https://arxiv.org/abs/2609.38579} {arXiv:2609.38579
  [nucl-th]} \BibitemShut {NoStop}%
\bibitem [{\citenamefont {Tang}\ \emph
  {et~al.}(2025{\natexlab{a}})\citenamefont {Tang}, \citenamefont {Wu},
  \citenamefont {Hanlon}, \citenamefont {Mukherjee}, \citenamefont
  {Petreczky},\ and\ \citenamefont {Rapp}}]{Tang:2025ypa}%
  \BibitemOpen
  \bibfield  {author} {\bibinfo {author} {\bibfnamefont {Z.}~\bibnamefont
  {Tang}}, \bibinfo {author} {\bibfnamefont {B.}~\bibnamefont {Wu}}, \bibinfo
  {author} {\bibfnamefont {A.}~\bibnamefont {Hanlon}}, \bibinfo {author}
  {\bibfnamefont {S.}~\bibnamefont {Mukherjee}}, \bibinfo {author}
  {\bibfnamefont {P.}~\bibnamefont {Petreczky}},\ and\ \bibinfo {author}
  {\bibfnamefont {R.}~\bibnamefont {Rapp}},\ }\bibfield  {title} {\bibinfo
  {title} {{Quarkonium Spectroscopy in the Quark-Gluon Plasma}},\ }\href
  {https://doi.org/10.1103/7zby-gy46} {\bibfield  {journal} {\bibinfo
  {journal} {Phys. Rev. Lett.}\ }\textbf {\bibinfo {volume} {135}},\ \bibinfo
  {pages} {142302} (\bibinfo {year} {2025}{\natexlab{a}})},\ \Eprint
  {https://arxiv.org/abs/2502.09044} {arXiv:2502.09044 [nucl-th]} \BibitemShut
  {NoStop}%
\bibitem [{\citenamefont {Lin}\ \emph {et~al.}(2026)\citenamefont {Lin},
  \citenamefont {Wang},\ and\ \citenamefont {Nazarewicz}}]{Lin:2025naa}%
  \BibitemOpen
  \bibfield  {author} {\bibinfo {author} {\bibfnamefont {Y.~R.}\ \bibnamefont
  {Lin}}, \bibinfo {author} {\bibfnamefont {S.~M.}\ \bibnamefont {Wang}},\ and\
  \bibinfo {author} {\bibfnamefont {W.}~\bibnamefont {Nazarewicz}},\ }\bibfield
   {title} {\bibinfo {title} {{Nuclear Radii of Proton-Unbound Systems}},\
  }\href {https://doi.org/10.1103/zz6w-qgrr} {\bibfield  {journal} {\bibinfo
  {journal} {Phys. Rev. Lett.}\ }\textbf {\bibinfo {volume} {136}},\ \bibinfo
  {pages} {122501} (\bibinfo {year} {2026})},\ \Eprint
  {https://arxiv.org/abs/2511.10238} {arXiv:2511.10238 [nucl-th]} \BibitemShut
  {NoStop}%
\bibitem [{\citenamefont {R{\"o}pke}\ \emph {et~al.}(1982)\citenamefont
  {R{\"o}pke}, \citenamefont {M{\"u}nchow},\ and\ \citenamefont
  {Schulz}}]{Ropke:1982ino}%
  \BibitemOpen
  \bibfield  {author} {\bibinfo {author} {\bibfnamefont {G.}~\bibnamefont
  {R{\"o}pke}}, \bibinfo {author} {\bibfnamefont {L.}~\bibnamefont
  {M{\"u}nchow}},\ and\ \bibinfo {author} {\bibfnamefont {H.}~\bibnamefont
  {Schulz}},\ }\bibfield  {title} {\bibinfo {title} {{Particle clustering and
  Mott transitions in nuclear matter at finite temperature}},\ }\href
  {https://doi.org/10.1016/0375-9474(82)90013-6} {\bibfield  {journal}
  {\bibinfo  {journal} {Nucl. Phys. A}\ }\textbf {\bibinfo {volume} {379}},\
  \bibinfo {pages} {536} (\bibinfo {year} {1982})}\BibitemShut {NoStop}%
\bibitem [{\citenamefont {R{\"o}pke}\ \emph {et~al.}(1983)\citenamefont
  {R{\"o}pke}, \citenamefont {Schmidt}, \citenamefont {M{\"u}nchow},\ and\
  \citenamefont {Schulz}}]{Ropke:1983lbc}%
  \BibitemOpen
  \bibfield  {author} {\bibinfo {author} {\bibfnamefont {G.}~\bibnamefont
  {R{\"o}pke}}, \bibinfo {author} {\bibfnamefont {M.}~\bibnamefont {Schmidt}},
  \bibinfo {author} {\bibfnamefont {L.}~\bibnamefont {M{\"u}nchow}},\ and\
  \bibinfo {author} {\bibfnamefont {H.}~\bibnamefont {Schulz}},\ }\bibfield
  {title} {\bibinfo {title} {{Particle clustering and Mott transition in
  nuclear matter at finite temperature (II)}},\ }\href
  {https://doi.org/10.1016/0375-9474(83)90265-8} {\bibfield  {journal}
  {\bibinfo  {journal} {Nucl. Phys. A}\ }\textbf {\bibinfo {volume} {399}},\
  \bibinfo {pages} {587} (\bibinfo {year} {1983})}\BibitemShut {NoStop}%
\bibitem [{\citenamefont {Typel}\ \emph {et~al.}(2010)\citenamefont {Typel},
  \citenamefont {Ropke}, \citenamefont {Klahn}, \citenamefont {Blaschke},\ and\
  \citenamefont {Wolter}}]{Typel:2009sy}%
  \BibitemOpen
  \bibfield  {author} {\bibinfo {author} {\bibfnamefont {S.}~\bibnamefont
  {Typel}}, \bibinfo {author} {\bibfnamefont {G.}~\bibnamefont {Ropke}},
  \bibinfo {author} {\bibfnamefont {T.}~\bibnamefont {Klahn}}, \bibinfo
  {author} {\bibfnamefont {D.}~\bibnamefont {Blaschke}},\ and\ \bibinfo
  {author} {\bibfnamefont {H.~H.}\ \bibnamefont {Wolter}},\ }\bibfield  {title}
  {\bibinfo {title} {{Composition and thermodynamics of nuclear matter with
  light clusters}},\ }\href {https://doi.org/10.1103/PhysRevC.81.015803}
  {\bibfield  {journal} {\bibinfo  {journal} {Phys. Rev. C}\ }\textbf {\bibinfo
  {volume} {81}},\ \bibinfo {pages} {015803} (\bibinfo {year} {2010})},\
  \Eprint {https://arxiv.org/abs/0908.2344} {arXiv:0908.2344 [nucl-th]}
  \BibitemShut {NoStop}%
\bibitem [{\citenamefont {Hagel}\ \emph {et~al.}(2012)\citenamefont {Hagel}
  \emph {et~al.}}]{Hagel:2011ws}%
  \BibitemOpen
  \bibfield  {author} {\bibinfo {author} {\bibfnamefont {K.}~\bibnamefont
  {Hagel}} \emph {et~al.},\ }\bibfield  {title} {\bibinfo {title}
  {{Experimental Determination of In-Medium Cluster Binding Energies and Mott
  Points in Nuclear Matter}},\ }\href
  {https://doi.org/10.1103/PhysRevLett.108.062702} {\bibfield  {journal}
  {\bibinfo  {journal} {Phys. Rev. Lett.}\ }\textbf {\bibinfo {volume} {108}},\
  \bibinfo {pages} {062702} (\bibinfo {year} {2012})},\ \Eprint
  {https://arxiv.org/abs/1110.4972} {arXiv:1110.4972 [nucl-ex]} \BibitemShut
  {NoStop}%
\bibitem [{\citenamefont {Cabrera}\ and\ \citenamefont
  {Rapp}(2007)}]{Cabrera:2006wh}%
  \BibitemOpen
  \bibfield  {author} {\bibinfo {author} {\bibfnamefont {D.}~\bibnamefont
  {Cabrera}}\ and\ \bibinfo {author} {\bibfnamefont {R.}~\bibnamefont {Rapp}},\
  }\bibfield  {title} {\bibinfo {title} {{T-matrix approach to quarkonium
  correlation functions in the QGP}},\ }\href
  {https://doi.org/10.1103/PhysRevD.76.114506} {\bibfield  {journal} {\bibinfo
  {journal} {Phys. Rev. D}\ }\textbf {\bibinfo {volume} {76}},\ \bibinfo
  {pages} {114506} (\bibinfo {year} {2007})},\ \Eprint
  {https://arxiv.org/abs/hep-ph/0611134} {arXiv:hep-ph/0611134} \BibitemShut
  {NoStop}%
\bibitem [{\citenamefont {Riek}\ and\ \citenamefont
  {Rapp}(2010)}]{Riek:2010fk}%
  \BibitemOpen
  \bibfield  {author} {\bibinfo {author} {\bibfnamefont {F.}~\bibnamefont
  {Riek}}\ and\ \bibinfo {author} {\bibfnamefont {R.}~\bibnamefont {Rapp}},\
  }\bibfield  {title} {\bibinfo {title} {{Quarkonia and heavy-quark relaxation
  times in the quark-gluon plasma}},\ }\href
  {https://doi.org/10.1103/PhysRevC.82.035201} {\bibfield  {journal} {\bibinfo
  {journal} {Phys. Rev. C}\ }\textbf {\bibinfo {volume} {82}},\ \bibinfo
  {pages} {035201} (\bibinfo {year} {2010})},\ \Eprint
  {https://arxiv.org/abs/1005.0769} {arXiv:1005.0769 [hep-ph]} \BibitemShut
  {NoStop}%
\bibitem [{\citenamefont {Liu}\ and\ \citenamefont {Rapp}(2018)}]{Liu:2017qah}%
  \BibitemOpen
  \bibfield  {author} {\bibinfo {author} {\bibfnamefont {S.~Y.~F.}\
  \bibnamefont {Liu}}\ and\ \bibinfo {author} {\bibfnamefont {R.}~\bibnamefont
  {Rapp}},\ }\bibfield  {title} {\bibinfo {title} {{$T$-matrix approach to
  quark-gluon plasma}},\ }\href {https://doi.org/10.1103/PhysRevC.97.034918}
  {\bibfield  {journal} {\bibinfo  {journal} {Phys. Rev. C}\ }\textbf {\bibinfo
  {volume} {97}},\ \bibinfo {pages} {034918} (\bibinfo {year} {2018})},\
  \Eprint {https://arxiv.org/abs/1711.03282} {arXiv:1711.03282 [nucl-th]}
  \BibitemShut {NoStop}%
\bibitem [{\citenamefont {Gao}\ \emph {et~al.}(1995)\citenamefont {Gao},
  \citenamefont {Zhang},\ and\ \citenamefont {Su}}]{Gao:1995nh}%
  \BibitemOpen
  \bibfield  {author} {\bibinfo {author} {\bibfnamefont {S.}~\bibnamefont
  {Gao}}, \bibinfo {author} {\bibfnamefont {Y.-J.}\ \bibnamefont {Zhang}},\
  and\ \bibinfo {author} {\bibfnamefont {R.-K.}\ \bibnamefont {Su}},\
  }\bibfield  {title} {\bibinfo {title} {{Masses of hadrons and nucleon-nucleon
  interaction at finite temperature and density in a quantum hadrodynamics
  model}},\ }\href {https://doi.org/10.1103/PhysRevC.52.380} {\bibfield
  {journal} {\bibinfo  {journal} {Phys. Rev. C}\ }\textbf {\bibinfo {volume}
  {52}},\ \bibinfo {pages} {380} (\bibinfo {year} {1995})}\BibitemShut
  {NoStop}%
\bibitem [{\citenamefont {Machleidt}\ \emph {et~al.}(1987)\citenamefont
  {Machleidt}, \citenamefont {Holinde},\ and\ \citenamefont
  {Elster}}]{Machleidt:1987hj}%
  \BibitemOpen
  \bibfield  {author} {\bibinfo {author} {\bibfnamefont {R.}~\bibnamefont
  {Machleidt}}, \bibinfo {author} {\bibfnamefont {K.}~\bibnamefont {Holinde}},\
  and\ \bibinfo {author} {\bibfnamefont {C.}~\bibnamefont {Elster}},\
  }\bibfield  {title} {\bibinfo {title} {{The Bonn Meson Exchange Model for the
  Nucleon Nucleon Interaction}},\ }\href
  {https://doi.org/10.1016/S0370-1573(87)80002-9} {\bibfield  {journal}
  {\bibinfo  {journal} {Phys. Rept.}\ }\textbf {\bibinfo {volume} {149}},\
  \bibinfo {pages} {1} (\bibinfo {year} {1987})}\BibitemShut {NoStop}%
\bibitem [{\citenamefont {van Hees}\ and\ \citenamefont
  {Rapp}(2005)}]{vanHees:2004vt}%
  \BibitemOpen
  \bibfield  {author} {\bibinfo {author} {\bibfnamefont {H.}~\bibnamefont {van
  Hees}}\ and\ \bibinfo {author} {\bibfnamefont {R.}~\bibnamefont {Rapp}},\
  }\bibfield  {title} {\bibinfo {title} {{Delta(1232) and nucleon spectral
  functions in hot hadronic matter}},\ }\href
  {https://doi.org/10.1016/j.physletb.2004.10.062} {\bibfield  {journal}
  {\bibinfo  {journal} {Phys. Lett. B}\ }\textbf {\bibinfo {volume} {606}},\
  \bibinfo {pages} {59} (\bibinfo {year} {2005})},\ \Eprint
  {https://arxiv.org/abs/nucl-th/0407050} {arXiv:nucl-th/0407050} \BibitemShut
  {NoStop}%
\bibitem [{\citenamefont {Tang}\ \emph
  {et~al.}(2025{\natexlab{b}})\citenamefont {Tang}, \citenamefont {Mukherjee},
  \citenamefont {Petreczky},\ and\ \citenamefont {Rapp}}]{Tang:2024dkz}%
  \BibitemOpen
  \bibfield  {author} {\bibinfo {author} {\bibfnamefont {Z.}~\bibnamefont
  {Tang}}, \bibinfo {author} {\bibfnamefont {S.}~\bibnamefont {Mukherjee}},
  \bibinfo {author} {\bibfnamefont {P.}~\bibnamefont {Petreczky}},\ and\
  \bibinfo {author} {\bibfnamefont {R.}~\bibnamefont {Rapp}},\ }\bibfield
  {title} {\bibinfo {title} {{Bottomonium properties in the quark-gluon plasma
  from a lattice-QCD informed T-matrix approach}},\ }\href
  {https://doi.org/10.1103/tdc8-mf37} {\bibfield  {journal} {\bibinfo
  {journal} {Phys. Rev. D}\ }\textbf {\bibinfo {volume} {112}},\ \bibinfo
  {pages} {034030} (\bibinfo {year} {2025}{\natexlab{b}})},\ \Eprint
  {https://arxiv.org/abs/2411.09132} {arXiv:2411.09132 [nucl-th]} \BibitemShut
  {NoStop}%
\bibitem [{\citenamefont {Rothkopf}(2020)}]{Rothkopf:2019ipj}%
  \BibitemOpen
  \bibfield  {author} {\bibinfo {author} {\bibfnamefont {A.}~\bibnamefont
  {Rothkopf}},\ }\bibfield  {title} {\bibinfo {title} {{Heavy Quarkonium in
  Extreme Conditions}},\ }\href {https://doi.org/10.1016/j.physrep.2020.02.006}
  {\bibfield  {journal} {\bibinfo  {journal} {Phys. Rept.}\ }\textbf {\bibinfo
  {volume} {858}},\ \bibinfo {pages} {1} (\bibinfo {year} {2020})},\ \Eprint
  {https://arxiv.org/abs/1912.02253} {arXiv:1912.02253 [hep-ph]} \BibitemShut
  {NoStop}%
\bibitem [{\citenamefont {Kim}\ \emph {et~al.}(2018)\citenamefont {Kim},
  \citenamefont {Petreczky},\ and\ \citenamefont {Rothkopf}}]{Kim:2018yhk}%
  \BibitemOpen
  \bibfield  {author} {\bibinfo {author} {\bibfnamefont {S.}~\bibnamefont
  {Kim}}, \bibinfo {author} {\bibfnamefont {P.}~\bibnamefont {Petreczky}},\
  and\ \bibinfo {author} {\bibfnamefont {A.}~\bibnamefont {Rothkopf}},\
  }\bibfield  {title} {\bibinfo {title} {{Quarkonium in-medium properties from
  realistic lattice NRQCD}},\ }\href {https://doi.org/10.1007/JHEP11(2018)088}
  {\bibfield  {journal} {\bibinfo  {journal} {JHEP}\ }\textbf {\bibinfo
  {volume} {11}},\ \bibinfo {pages} {088}},\ \Eprint
  {https://arxiv.org/abs/1808.08781} {arXiv:1808.08781 [hep-lat]} \BibitemShut
  {NoStop}%
\bibitem [{\citenamefont {Thakur}\ \emph {et~al.}(2020)\citenamefont {Thakur},
  \citenamefont {Haque},\ and\ \citenamefont {Hirono}}]{Thakur:2020ifi}%
  \BibitemOpen
  \bibfield  {author} {\bibinfo {author} {\bibfnamefont {L.}~\bibnamefont
  {Thakur}}, \bibinfo {author} {\bibfnamefont {N.}~\bibnamefont {Haque}},\ and\
  \bibinfo {author} {\bibfnamefont {Y.}~\bibnamefont {Hirono}},\ }\bibfield
  {title} {\bibinfo {title} {{Heavy quarkonia in a bulk viscous medium}},\
  }\href {https://doi.org/10.1007/JHEP06(2020)071} {\bibfield  {journal}
  {\bibinfo  {journal} {JHEP}\ }\textbf {\bibinfo {volume} {06}},\ \bibinfo
  {pages} {071}},\ \Eprint {https://arxiv.org/abs/2004.03426} {arXiv:2004.03426
  [hep-ph]} \BibitemShut {NoStop}%
\bibitem [{\citenamefont {MOTT}(1968)}]{MOTT:1968tyq}%
  \BibitemOpen
  \bibfield  {author} {\bibinfo {author} {\bibfnamefont {N.~F.}\ \bibnamefont
  {MOTT}},\ }\bibfield  {title} {\bibinfo {title} {{Metal-Insulator
  Transition}},\ }\href {https://doi.org/10.1103/RevModPhys.40.677} {\bibfield
  {journal} {\bibinfo  {journal} {Rev. Mod. Phys.}\ }\textbf {\bibinfo {volume}
  {40}},\ \bibinfo {pages} {677} (\bibinfo {year} {1968})}\BibitemShut
  {NoStop}%
\bibitem [{\citenamefont {Schmidt}\ \emph {et~al.}(1990)\citenamefont
  {Schmidt}, \citenamefont {R\"opke},\ and\ \citenamefont
  {Schulz}}]{Schmidt:1990oyr}%
  \BibitemOpen
  \bibfield  {author} {\bibinfo {author} {\bibfnamefont {M.}~\bibnamefont
  {Schmidt}}, \bibinfo {author} {\bibfnamefont {G.}~\bibnamefont {R\"opke}},\
  and\ \bibinfo {author} {\bibfnamefont {H.}~\bibnamefont {Schulz}},\
  }\bibfield  {title} {\bibinfo {title} {{Generalized beth-uhlenbeck approach
  for hot nuclear matter}},\ }\href
  {https://doi.org/10.1016/0003-4916(90)90340-T} {\bibfield  {journal}
  {\bibinfo  {journal} {Annals Phys.}\ }\textbf {\bibinfo {volume} {202}},\
  \bibinfo {pages} {57} (\bibinfo {year} {1990})}\BibitemShut {NoStop}%
\bibitem [{\citenamefont {R{\"o}pke}(2015{\natexlab{a}})}]{Ropke:2014fia}%
  \BibitemOpen
  \bibfield  {author} {\bibinfo {author} {\bibfnamefont {G.}~\bibnamefont
  {R{\"o}pke}},\ }\bibfield  {title} {\bibinfo {title} {{Nuclear matter
  equation of state including two-, three-, and four-nucleon correlations}},\
  }\href {https://doi.org/10.1103/PhysRevC.92.054001} {\bibfield  {journal}
  {\bibinfo  {journal} {Phys. Rev. C}\ }\textbf {\bibinfo {volume} {92}},\
  \bibinfo {pages} {054001} (\bibinfo {year} {2015}{\natexlab{a}})},\ \Eprint
  {https://arxiv.org/abs/1411.4593} {arXiv:1411.4593 [nucl-th]} \BibitemShut
  {NoStop}%
\bibitem [{\citenamefont {R{\"o}pke}(2015{\natexlab{b}})}]{Ropke:2015tha}%
  \BibitemOpen
  \bibfield  {author} {\bibinfo {author} {\bibfnamefont {G.}~\bibnamefont
  {R{\"o}pke}},\ }\bibfield  {title} {\bibinfo {title} {{Clusters in nuclear
  matter and Mott points}},\ }\href {https://doi.org/10.1134/S106377961505024X}
  {\bibfield  {journal} {\bibinfo  {journal} {Phys. Part. Nucl.}\ }\textbf
  {\bibinfo {volume} {46}},\ \bibinfo {pages} {772} (\bibinfo {year}
  {2015}{\natexlab{b}})},\ \Eprint {https://arxiv.org/abs/1501.01222}
  {arXiv:1501.01222 [nucl-th]} \BibitemShut {NoStop}%
\bibitem [{\citenamefont {Typel}(2020)}]{Typel:2020dpn}%
  \BibitemOpen
  \bibfield  {author} {\bibinfo {author} {\bibfnamefont {S.}~\bibnamefont
  {Typel}},\ }\bibfield  {title} {\bibinfo {title} {{Clusters as surrogate for
  explicit short-range correlations in relativistic mean-field models}},\
  }\href {https://doi.org/10.1140/epjst/e2020-000060-6} {\bibfield  {journal}
  {\bibinfo  {journal} {Eur. Phys. J. ST}\ }\textbf {\bibinfo {volume} {229}},\
  \bibinfo {pages} {3433} (\bibinfo {year} {2020})}\BibitemShut {NoStop}%
\bibitem [{\citenamefont {Burrello}\ and\ \citenamefont
  {Typel}(2022)}]{Burrello:2022tjw}%
  \BibitemOpen
  \bibfield  {author} {\bibinfo {author} {\bibfnamefont {S.}~\bibnamefont
  {Burrello}}\ and\ \bibinfo {author} {\bibfnamefont {S.}~\bibnamefont
  {Typel}},\ }\bibfield  {title} {\bibinfo {title} {{Embedding short-range
  correlations in relativistic density functionals through quasi-deuterons}},\
  }\href {https://doi.org/10.1140/epja/s10050-022-00765-z} {\bibfield
  {journal} {\bibinfo  {journal} {Eur. Phys. J. A}\ }\textbf {\bibinfo {volume}
  {58}},\ \bibinfo {pages} {120} (\bibinfo {year} {2022})},\ \Eprint
  {https://arxiv.org/abs/2203.14635} {arXiv:2203.14635 [nucl-th]} \BibitemShut
  {NoStop}%
\bibitem [{\citenamefont {Meng}\ and\ \citenamefont {Xu}(2026)}]{Meng:2026zzm}%
  \BibitemOpen
  \bibfield  {author} {\bibinfo {author} {\bibfnamefont {Q.}~\bibnamefont
  {Meng}}\ and\ \bibinfo {author} {\bibfnamefont {C.}~\bibnamefont {Xu}},\
  }\bibfield  {title} {\bibinfo {title} {{Light nuclei embedded in a nuclear
  medium: Clustering and Mott transitions}},\ }\href
  {https://doi.org/10.1103/ccbm-lk5v} {\bibfield  {journal} {\bibinfo
  {journal} {Phys. Rev. C}\ }\textbf {\bibinfo {volume} {113}},\ \bibinfo
  {pages} {014324} (\bibinfo {year} {2026})},\ \Eprint
  {https://arxiv.org/abs/2601.08145} {arXiv:2601.08145 [nucl-th]} \BibitemShut
  {NoStop}%
\bibitem [{\citenamefont {Armstrong}\ \emph {et~al.}(2000)\citenamefont
  {Armstrong} \emph {et~al.}}]{E864:2000loc}%
  \BibitemOpen
  \bibfield  {author} {\bibinfo {author} {\bibfnamefont {T.~A.}\ \bibnamefont
  {Armstrong}} \emph {et~al.} (\bibinfo {collaboration} {E864}),\ }\bibfield
  {title} {\bibinfo {title} {{Anti-deuteron yield at the AGS and coalescence
  implications}},\ }\href {https://doi.org/10.1103/PhysRevLett.85.2685}
  {\bibfield  {journal} {\bibinfo  {journal} {Phys. Rev. Lett.}\ }\textbf
  {\bibinfo {volume} {85}},\ \bibinfo {pages} {2685} (\bibinfo {year}
  {2000})},\ \Eprint {https://arxiv.org/abs/nucl-ex/0005001}
  {arXiv:nucl-ex/0005001} \BibitemShut {NoStop}%
\bibitem [{\citenamefont {Adam}\ \emph {et~al.}(2019)\citenamefont {Adam} \emph
  {et~al.}}]{STAR:2019sjh}%
  \BibitemOpen
  \bibfield  {author} {\bibinfo {author} {\bibfnamefont {J.}~\bibnamefont
  {Adam}} \emph {et~al.} (\bibinfo {collaboration} {STAR}),\ }\bibfield
  {title} {\bibinfo {title} {{Beam energy dependence of (anti-)deuteron
  production in Au + Au collisions at the BNL Relativistic Heavy Ion
  Collider}},\ }\href {https://doi.org/10.1103/PhysRevC.99.064905} {\bibfield
  {journal} {\bibinfo  {journal} {Phys. Rev. C}\ }\textbf {\bibinfo {volume}
  {99}},\ \bibinfo {pages} {064905} (\bibinfo {year} {2019})},\ \Eprint
  {https://arxiv.org/abs/1903.11778} {arXiv:1903.11778 [nucl-ex]} \BibitemShut
  {NoStop}%
\bibitem [{\citenamefont {Borsanyi}\ \emph {et~al.}(2024)\citenamefont
  {Borsanyi}, \citenamefont {Fodor}, \citenamefont {Guenther}, \citenamefont
  {Parotto}, \citenamefont {Pasztor}, \citenamefont {Pirelli}, \citenamefont
  {Szabo},\ and\ \citenamefont {Wong}}]{Borsanyi:2024xrx}%
  \BibitemOpen
  \bibfield  {author} {\bibinfo {author} {\bibfnamefont {S.}~\bibnamefont
  {Borsanyi}}, \bibinfo {author} {\bibfnamefont {Z.}~\bibnamefont {Fodor}},
  \bibinfo {author} {\bibfnamefont {J.~N.}\ \bibnamefont {Guenther}}, \bibinfo
  {author} {\bibfnamefont {P.}~\bibnamefont {Parotto}}, \bibinfo {author}
  {\bibfnamefont {A.}~\bibnamefont {Pasztor}}, \bibinfo {author} {\bibfnamefont
  {L.}~\bibnamefont {Pirelli}}, \bibinfo {author} {\bibfnamefont {K.~K.}\
  \bibnamefont {Szabo}},\ and\ \bibinfo {author} {\bibfnamefont {C.~H.}\
  \bibnamefont {Wong}},\ }\bibfield  {title} {\bibinfo {title} {{QCD
  deconfinement transition line up to {\ensuremath{\mu}}B=400{\,}{\,}MeV from
  finite volume lattice simulations}},\ }\href
  {https://doi.org/10.1103/PhysRevD.110.114507} {\bibfield  {journal} {\bibinfo
   {journal} {Phys. Rev. D}\ }\textbf {\bibinfo {volume} {110}},\ \bibinfo
  {pages} {114507} (\bibinfo {year} {2024})},\ \Eprint
  {https://arxiv.org/abs/2410.06216} {arXiv:2410.06216 [hep-lat]} \BibitemShut
  {NoStop}%
\bibitem [{\citenamefont {Borsanyi}\ \emph {et~al.}(2020)\citenamefont
  {Borsanyi}, \citenamefont {Fodor}, \citenamefont {Guenther}, \citenamefont
  {Kara}, \citenamefont {Katz}, \citenamefont {Parotto}, \citenamefont
  {Pasztor}, \citenamefont {Ratti},\ and\ \citenamefont
  {Szabo}}]{Borsanyi:2020fev}%
  \BibitemOpen
  \bibfield  {author} {\bibinfo {author} {\bibfnamefont {S.}~\bibnamefont
  {Borsanyi}}, \bibinfo {author} {\bibfnamefont {Z.}~\bibnamefont {Fodor}},
  \bibinfo {author} {\bibfnamefont {J.~N.}\ \bibnamefont {Guenther}}, \bibinfo
  {author} {\bibfnamefont {R.}~\bibnamefont {Kara}}, \bibinfo {author}
  {\bibfnamefont {S.~D.}\ \bibnamefont {Katz}}, \bibinfo {author}
  {\bibfnamefont {P.}~\bibnamefont {Parotto}}, \bibinfo {author} {\bibfnamefont
  {A.}~\bibnamefont {Pasztor}}, \bibinfo {author} {\bibfnamefont
  {C.}~\bibnamefont {Ratti}},\ and\ \bibinfo {author} {\bibfnamefont {K.~K.}\
  \bibnamefont {Szabo}},\ }\bibfield  {title} {\bibinfo {title} {{QCD Crossover
  at Finite Chemical Potential from Lattice Simulations}},\ }\href
  {https://doi.org/10.1103/PhysRevLett.125.052001} {\bibfield  {journal}
  {\bibinfo  {journal} {Phys. Rev. Lett.}\ }\textbf {\bibinfo {volume} {125}},\
  \bibinfo {pages} {052001} (\bibinfo {year} {2020})},\ \Eprint
  {https://arxiv.org/abs/2002.02821} {arXiv:2002.02821 [hep-lat]} \BibitemShut
  {NoStop}%
\bibitem [{\citenamefont {Adamczyk}\ \emph {et~al.}(2017)\citenamefont
  {Adamczyk} \emph {et~al.}}]{STAR:2017sal}%
  \BibitemOpen
  \bibfield  {author} {\bibinfo {author} {\bibfnamefont {L.}~\bibnamefont
  {Adamczyk}} \emph {et~al.} (\bibinfo {collaboration} {STAR}),\ }\bibfield
  {title} {\bibinfo {title} {{Bulk Properties of the Medium Produced in
  Relativistic Heavy-Ion Collisions from the Beam Energy Scan Program}},\
  }\href {https://doi.org/10.1103/PhysRevC.96.044904} {\bibfield  {journal}
  {\bibinfo  {journal} {Phys. Rev. C}\ }\textbf {\bibinfo {volume} {96}},\
  \bibinfo {pages} {044904} (\bibinfo {year} {2017})},\ \Eprint
  {https://arxiv.org/abs/1701.07065} {arXiv:1701.07065 [nucl-ex]} \BibitemShut
  {NoStop}%
\bibitem [{\citenamefont {Lu}\ \emph {et~al.}(2025)\citenamefont {Lu},
  \citenamefont {Gao},\ and\ \citenamefont {Liu}}]{Lu:2025pqz}%
  \BibitemOpen
  \bibfield  {author} {\bibinfo {author} {\bibfnamefont {Y.}~\bibnamefont
  {Lu}}, \bibinfo {author} {\bibfnamefont {F.}~\bibnamefont {Gao}},\ and\
  \bibinfo {author} {\bibfnamefont {Y.-x.}\ \bibnamefont {Liu}},\ }\href@noop
  {} {\bibinfo {title} {{Revisiting the first-order QCD phase transition in
  dense strong interaction matter}}} (\bibinfo {year} {2025}),\ \Eprint
  {https://arxiv.org/abs/2509.02974} {arXiv:2509.02974 [hep-ph]} \BibitemShut
  {NoStop}%
\bibitem [{\citenamefont {Sumiyoshi}\ and\ \citenamefont
  {Roepke}(2008)}]{Sumiyoshi:2008qv}%
  \BibitemOpen
  \bibfield  {author} {\bibinfo {author} {\bibfnamefont {K.}~\bibnamefont
  {Sumiyoshi}}\ and\ \bibinfo {author} {\bibfnamefont {G.}~\bibnamefont
  {Roepke}},\ }\bibfield  {title} {\bibinfo {title} {{Appearance of light
  clusters in post-bounce evolution of core-collapse supernovae}},\ }\href
  {https://doi.org/10.1103/PhysRevC.77.055804} {\bibfield  {journal} {\bibinfo
  {journal} {Phys. Rev. C}\ }\textbf {\bibinfo {volume} {77}},\ \bibinfo
  {pages} {055804} (\bibinfo {year} {2008})},\ \Eprint
  {https://arxiv.org/abs/0801.0110} {arXiv:0801.0110 [astro-ph]} \BibitemShut
  {NoStop}%
\bibitem [{\citenamefont {Fischer}\ \emph {et~al.}(2020)\citenamefont
  {Fischer}, \citenamefont {Typel}, \citenamefont {R{\"o}pke}, \citenamefont
  {Bastian},\ and\ \citenamefont {Mart{\'\i}nez-Pinedo}}]{Fischer:2020krf}%
  \BibitemOpen
  \bibfield  {author} {\bibinfo {author} {\bibfnamefont {T.}~\bibnamefont
  {Fischer}}, \bibinfo {author} {\bibfnamefont {S.}~\bibnamefont {Typel}},
  \bibinfo {author} {\bibfnamefont {G.}~\bibnamefont {R{\"o}pke}}, \bibinfo
  {author} {\bibfnamefont {N.-U.~F.}\ \bibnamefont {Bastian}},\ and\ \bibinfo
  {author} {\bibfnamefont {G.}~\bibnamefont {Mart{\'\i}nez-Pinedo}},\
  }\bibfield  {title} {\bibinfo {title} {{Medium modifications for light and
  heavy nuclear clusters in simulations of core collapse supernovae -- Impact
  on equation of state and weak interactions}},\ }\href
  {https://doi.org/10.1103/PhysRevC.102.055807} {\bibfield  {journal} {\bibinfo
   {journal} {Phys. Rev. C}\ }\textbf {\bibinfo {volume} {102}},\ \bibinfo
  {pages} {055807} (\bibinfo {year} {2020})},\ \Eprint
  {https://arxiv.org/abs/2008.13608} {arXiv:2008.13608 [astro-ph.HE]}
  \BibitemShut {NoStop}%
\bibitem [{\citenamefont {Machleidt}(2001)}]{Machleidt:2000ge}%
  \BibitemOpen
  \bibfield  {author} {\bibinfo {author} {\bibfnamefont {R.}~\bibnamefont
  {Machleidt}},\ }\bibfield  {title} {\bibinfo {title} {{The High precision,
  charge dependent Bonn nucleon-nucleon potential (CD-Bonn)}},\ }\href
  {https://doi.org/10.1103/PhysRevC.63.024001} {\bibfield  {journal} {\bibinfo
  {journal} {Phys. Rev. C}\ }\textbf {\bibinfo {volume} {63}},\ \bibinfo
  {pages} {024001} (\bibinfo {year} {2001})},\ \Eprint
  {https://arxiv.org/abs/nucl-th/0006014} {arXiv:nucl-th/0006014} \BibitemShut
  {NoStop}%
\bibitem [{\citenamefont {Beane}\ \emph {et~al.}(2012)\citenamefont {Beane},
  \citenamefont {Chang}, \citenamefont {Detmold}, \citenamefont {Lin},
  \citenamefont {Luu}, \citenamefont {Orginos}, \citenamefont {Parreno},
  \citenamefont {Savage}, \citenamefont {Torok},\ and\ \citenamefont
  {Walker-Loud}}]{NPLQCD:2011naw}%
  \BibitemOpen
  \bibfield  {author} {\bibinfo {author} {\bibfnamefont {S.~R.}\ \bibnamefont
  {Beane}}, \bibinfo {author} {\bibfnamefont {E.}~\bibnamefont {Chang}},
  \bibinfo {author} {\bibfnamefont {W.}~\bibnamefont {Detmold}}, \bibinfo
  {author} {\bibfnamefont {H.~W.}\ \bibnamefont {Lin}}, \bibinfo {author}
  {\bibfnamefont {T.~C.}\ \bibnamefont {Luu}}, \bibinfo {author} {\bibfnamefont
  {K.}~\bibnamefont {Orginos}}, \bibinfo {author} {\bibfnamefont
  {A.}~\bibnamefont {Parreno}}, \bibinfo {author} {\bibfnamefont {M.~J.}\
  \bibnamefont {Savage}}, \bibinfo {author} {\bibfnamefont {A.}~\bibnamefont
  {Torok}},\ and\ \bibinfo {author} {\bibfnamefont {A.}~\bibnamefont
  {Walker-Loud}} (\bibinfo {collaboration} {NPLQCD}),\ }\bibfield  {title}
  {\bibinfo {title} {{The Deuteron and Exotic Two-Body Bound States from
  Lattice QCD}},\ }\href {https://doi.org/10.1103/PhysRevD.85.054511}
  {\bibfield  {journal} {\bibinfo  {journal} {Phys. Rev. D}\ }\textbf {\bibinfo
  {volume} {85}},\ \bibinfo {pages} {054511} (\bibinfo {year} {2012})},\
  \Eprint {https://arxiv.org/abs/1109.2889} {arXiv:1109.2889 [hep-lat]}
  \BibitemShut {NoStop}%
\end{thebibliography}

%

\newpage
\begin{widetext}

\section*{\NoCaseChange{\fontsize{12pt}{17pt}\selectfont
Supplemental Material for
``Melting of Deuteron and Antideuteron in Hot Hadronic Matter''}}

\begin{center}
    Zhanduo Tang, Li-Yuan Zhang, Kai-Jia Sun,
    Nathan Holt, Ralf Rapp, and Yu-Gang Ma
\end{center}

\vspace{0.3cm}

\indent\emph{$N\text{-}N$ potential in the medium}.---
The in-medium $N\text{-}N$ interaction adopted in this work is taken from the
medium-modified one-boson-exchange Bonn potential of
Ref.~\cite{Gao:1995nh}. In coordinate space, it is given by the sum of
the $\pi$, $\sigma$, $\omega$, and $\rho$ exchanges,
\begin{equation}
V(r;T,\mu_B)
=
V_\pi(r;T,\mu_B)
+
V_\sigma(r;T,\mu_B)
+
V_\omega(r;T,\mu_B)
+
V_\rho(r;T,\mu_B) \ .
\label{eq:VNN_supp}
\end{equation}
The individual contributions can be expressed compactly in the following form
\begin{align}
V_i(r;T,\mu_B)
=
\mathcal{I}_i\Bigg[
&C_i^{\rm C}\,Y(x_i)
+C_i^{\rm SS}\,Y(x_i)
 \bigl(\boldsymbol{\sigma}_1\cdot\boldsymbol{\sigma}_2\bigr)
+C_i^{\rm T}\,Z(x_i)S_{12}
+C_i^{\rm LS}\,
 \frac{1}{x_i}\frac{dY(x_i)}{dx_i}
 \boldsymbol{S}\cdot\boldsymbol{L}
\Bigg],
\label{eq:Vi_supp}
\end{align}
where
\begin{equation}
Y(x)=\frac{e^{-x}}{x},
\qquad
Z(x)=
\left(
1+\frac{3}{x}+\frac{3}{x^2}
\right)Y(x),
\qquad
x_i=m_i^*(T,\mu_B)r .
\label{eq:Yukawa_supp}
\end{equation}
Here,
$\mathcal{I}_{\pi,\rho}
=\boldsymbol{\tau}_1\cdot\boldsymbol{\tau}_2$
and $\mathcal{I}_{\sigma,\omega}=1$ denote the corresponding isospin operators. The coefficients $C_i^{\rm C}$, $C_i^{\rm SS}$,
$C_i^{\rm T}$, and $C_i^{\rm LS}$ are determined by the
meson-nucleon couplings and the in-medium meson masses. Depending on the exchanged meson, some of these
operator components are absent. The complete expressions for the
individual exchange contributions and the calculation of the
medium-dependent meson masses are given in
Ref.~\cite{Gao:1995nh}.

Before applying this interaction in hot and dense matter, let us clarify its  calibration in vacuum. Due to the presence of a strong tensor force in the standard Bonn potential, a full calculation of the $N\text{-}N$ $T$-matrix generally requires solving a
set of coupled equations that couple the $^3S_1$ and $^3D_1$ channels. However, the $D$-wave component contributes only a rather small fraction to
the total deuteron wave function, typically less than
$5\%$ to the total state probability in realistic Bonn-type potentials~\cite{Machleidt:1987hj,Machleidt:2000ge}. To circumvent the substantial numerical complexity of the coupled-channel problem while retaining a simplified computational framework, we restrict our analysis to the $S$-wave channel. Since the primary focus of the present work is on the relative medium modifications rather than the quantitative vacuum structure, this
simplification is not expected to affect our main conclusions. To compensate for the missing attraction from the omitted $D$-wave component and ensure the baseline reliability of this approximation,
we increase the vacuum $\rho$-meson coupling constant by $40\%$, so that
the resulting simplified $S$-wave potential reproduces the experimental
vacuum deuteron binding energy of
$2.22\,\mathrm{MeV}$~\cite{VanDerLeun:1982bhg,NPLQCD:2011naw},
thereby providing a calibrated benchmark for our subsequent
in-medium investigations.

We next examine the temperature dependence of the potential at zero
baryon chemical potential, $\mu_B=0$. As shown in
Fig.~\ref{fig_Vcompare}, the $N\text{-}N$ potential initially
becomes more attractive with increasing temperature, reaches its
maximum strength around $T\sim125\,\mathrm{MeV}$, and subsequently
weakens.
\begin{figure}[htb]
\centering
\includegraphics[width=0.45\textwidth]{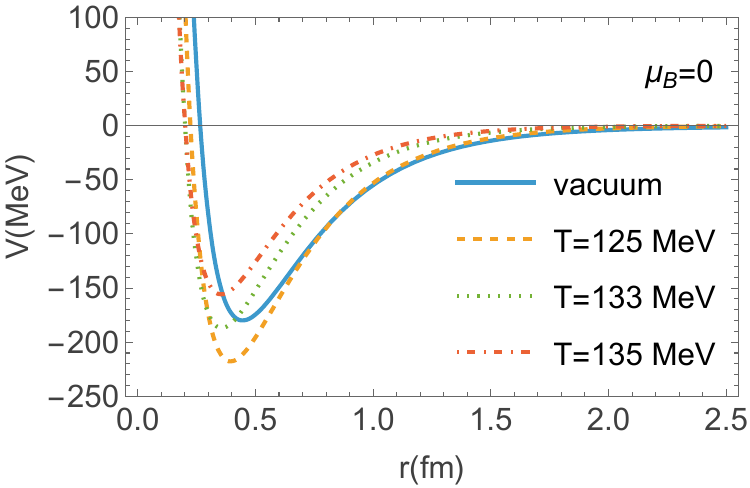}
\caption{The in-medium $N\text{-}N$ potential as a function of the
spatial separation $r$ at selected temperatures and zero baryon
chemical potential, $\mu_B=0$.}
\label{fig_Vcompare}
\end{figure}
The non-monotonic temperature dependence of the total $N\text{-}N$ potential can be understood from the competition between the polynomial and exponential factors in its Yukawa structures. In Ref.~\cite{Gao:1995nh}, the effective masses of all relevant mesons increase monotonically with temperature. 
For the $\pi$ and $\rho$ mesons, their attractive contributions in the considered channel are dominated by terms proportional to $m_{\pi,\rho}^{*\,2}
e^{-m_{\pi,\rho}^*r}$.
For the light pion, with a vacuum mass of $m_\pi\simeq138\,\mathrm{MeV}$, the polynomial enhancement from $m_\pi^{*\,2}$ initially outweighs the exponential suppression as the temperature increases, leading to a stronger pion-mediated attraction. Conversely, the much heavier $\rho$ meson, with a vacuum mass of $m_\rho\simeq770\,\mathrm{MeV}$, is sufficiently massive that the exponential screening dominates, causing its attractive contribution to decrease monotonically.
The attractive $\sigma$ and repulsive $\omega$ contributions have the approximate mass dependence
$V_{\sigma,\omega}(r)
\sim
e^{-m_{\sigma,\omega}^*r}
\left(
1\pm
\frac{m_{\sigma,\omega}^{*\,2}}{4m_N^2}
\right),
\label{eq:sigmaomega_scaling_supp}$
up to the corresponding coupling constants and common spatial factors. Because the nucleon mass is significantly larger than the meson masses,
$4m_N^2\gg m_{\sigma,\omega}^{*\,2}$, the factor in parentheses remains of order unity. Their temperature evolution is therefore governed primarily by the exponential screening, which reduces both
contributions as the corresponding meson masses increase.
Consequently, at $T\lesssim125\,\mathrm{MeV}$, the rapid growth of the pion-mediated attraction overcomes the monotonic suppression of the other meson-exchange contributions and deepens the total $N\text{-}N$ potential. At higher temperatures, exponential
screening becomes dominant, causing the potential to weaken. This competition provides the microscopic origin of the non-monotonic temperature dependence of the deuteron binding energy discussed in
the main text.

Finally, we check the sensitivity of the melting temperature to the vacuum coupling fit. Increasing $g_\sigma$ by about $13\%$ or decreasing $g_\omega$ by about $11\%$ reproduces the vacuum deuteron binding energy and gives melting temperatures near $133$ and $137\,\mathrm{MeV}$ at $\mu_B=0$, respectively, close to the $135\,\mathrm{MeV}$ result from the $g_\rho$ fit used in the main text. For the much lighter pion, whose exchange has a longer range, fitting the binding energy by varying $g_\pi$ alone requires an increase of about $120\%$ and yields a vacuum potential markedly different from the other fits, so we do not discuss this case further.

\indent\emph{Temperature dependence of the deuteron pole residue}.---
To examine the disappearance of the deuteron pole, we evaluate a contour integral of $T_{NN}(z,0,0)$ introduced in Eq.~\eqref{residue}. We employ a circular contour in the complex-energy plane, parametrized as
\begin{equation}
z(\theta)=z_C+r_C e^{i\theta},
\qquad 0\leq\theta<2\pi.
\end{equation}
Here $z_C$ and $r_C$ denote the center and radius of the contour. When a deuteron pole is found, we set $z_C=z_{\rm pole}$, with $z_{\rm pole}$ determined from Eq.~\eqref{polecriterion}. The contour integral is then evaluated numerically as
\begin{equation}
I_C
=\frac{r_C}{2\pi}\int_0^{2\pi}
e^{i\theta}T_{NN}(z(\theta),0,0)\,d\theta.
\label{contourIntegral}
\end{equation}
When $C$ encloses the deuteron pole,
$I_C=\operatorname{Res}(T_{NN},z_{\rm pole})$.
At temperatures where the deuteron pole is found, we have checked that $I_C$ remains stable when varying the contour radius $r_C$ between $0.005$ and $0.01\,\mathrm{MeV}$.
At higher temperatures, we obtain trial contour centers by linearly extrapolating the pole positions found at lower temperatures.
Even when $r_C$ is increased to $0.1\,\mathrm{MeV}$, 10--20 times the radii used where the pole is found, the magnitudes of the contour integrals remain at the $10^{-5}\,\mathrm{GeV}^{-1}$ level or below and are negligible compared with the finite residues at lower temperatures.
Figure~\ref{Res} shows $|I_C|$ as a function of temperature
at $\mu_B=0$. It remains finite when $E_b$ vanishes near
$T=130\,\mathrm{MeV}$ and decreases rapidly as the melting
temperature is approached. At $T\geq135\,\mathrm{MeV}$,
no deuteron pole is found, and the contour integrals at the trial locations are vanishing.

\begin{figure}[htb]
\centering
\includegraphics[width=0.45\textwidth]{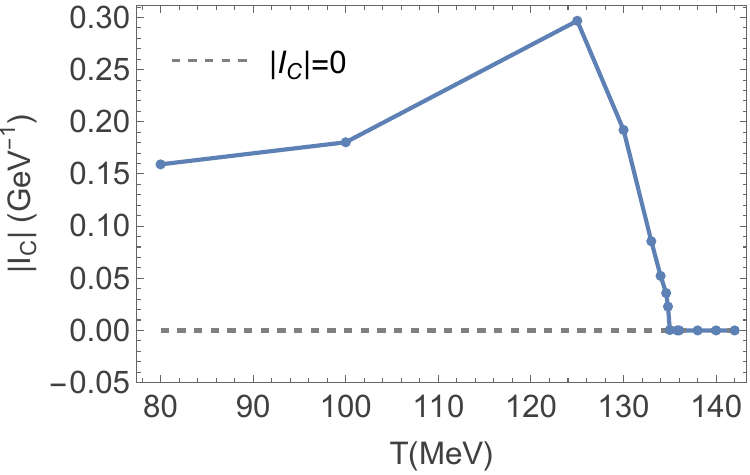}
\caption{Magnitude of the contour integral, $|I_C|$, as a function of temperature at zero baryon chemical potential.}
\label{Res}
\end{figure}

\end{widetext}

\end{document}